\documentclass[11pt]{article}

\usepackage[letterpaper,margin=1in]{geometry}
\usepackage{microtype}
\usepackage{amsmath,amssymb,amsthm,mathtools}
\usepackage{fontspec}
\usepackage[warnings-off={mathtools-colon,mathtools-overbracket}]{unicode-math}
\usepackage{booktabs,array}
\usepackage{graphicx}
\usepackage{placeins}
\usepackage[numbers,square,sort]{natbib}
\usepackage[hidelinks]{hyperref}

\hypersetup{
  pdftitle={Completed Price Tapes Reduce Decision Complexity in AMM Execution},
  pdfauthor={Jinrui Yang},
  pdfsubject={Completed price tapes and minimax decision complexity in automated market maker execution},
  pdfkeywords={automated market makers, optimal execution, price tapes, recovery information, bounded rate execution, minimax learning}
}

\newtheorem{theorem}{Theorem}
\newtheorem{proposition}{Proposition}
\newtheorem{corollary}{Corollary}
\newtheorem{lemma}{Lemma}[section]
\theoremstyle{definition}
\newtheorem{definition}{Definition}

\theoremstyle{remark}

\newcommand{\R}{\mathbb R}
\newcommand{\Vset}{\mathcal V_R(Q)}
\newcommand{\Hcm}{\mathcal H_{\mathsf K}}
\newcommand{\eps}{\varepsilon}
\newcommand{\1}{\mathbf 1}

\title{Completed Price Tapes Reduce Decision Complexity in AMM Execution}
\author{Jinrui Yang\thanks{National University of Singapore. Email: \href{mailto:yangjinrui@u.nus.edu}{yangjinrui@u.nus.edu}.}}
\date{}

\begin{document}

\maketitle

\begin{abstract}
Execution through an automated market maker displaces the pool price, and its recovery affects the cost of later trades. We study how a completed price tape reduces the calibration required to choose an accurate bounded rate execution schedule. The recovery law belongs to a known one parameter family of positive exponential mixtures. Each calibration episode produces a price tape covering execution and recovery, together with its realized cost, under the same integrated Gaussian price noise. The price contribution to realized cost is a weighted summary of the trajectory. The recovery response carries additional information for every admissible calibration schedule, so the tape retains a strict Fisher information advantage after each observation model chooses its own optimal calibration schedule. This comparison holds even when realized cost has no additional independent disturbance. For regular recovery models, we connect optimized information to execution regret through the local variation of the optimal schedule. We derive matching minimax constants for the number of episodes budgeted in advance and obtain the same constants for the worst case expected count under adaptive stopping. The ratio of tape to cost episode counts converges to the optimized cost to tape information ratio, strictly below one. Longer recovery windows increase tape information, while sufficiently fine sampling and small known covariance perturbations preserve the advantage. Completed price tapes thereby reduce the calibration needed for accurate execution decisions.
\end{abstract}


\section{Introduction}
\label{sec:introduction}

A trade through an automated market maker displaces the pool price. An execution schedule distributes a fixed order across time, and its cost depends on how the price recovers between trades. Learning the recovery law therefore helps select a schedule with low execution cost. A calibration episode consists of an order followed by a prescribed recovery window. At episode close, the learner receives either the realized cost or that cost together with the completed price tape covering execution and recovery. Both observations come from the same price process, and the two learners face the same execution constraints. We measure decision complexity by the number of episodes needed to select a schedule whose execution cost is within a prescribed tolerance of the optimum under the true recovery law, with a common confidence guarantee. We prove that completed price tapes reduce this requirement even after each observation model optimizes its calibration schedule, and quantify the reduction.

Classical execution models optimize trading under a specified impact law \citep{bertsimaslo1998,almgrenchriss2001}. Positive mixtures of exponential modes provide a useful model of transient recovery \citep{alfonsischied2013,schiedstrehle2018,schillingsongvondracek2012}. AMM models connect these dynamics to pool mechanics and execution costs \citep{carteadrissimonga2025execution,baudechallettoke2026}. We use their local recovery structure in a bounded rate execution problem. We assume that the functions defining the one parameter recovery family are known. Its scalar parameter is learned from independent calibration episodes.

Price trajectory information has a developed statistical foundation. \citet{lietal2024trajectory} compare trajectory and VWAP information under a shared price process and characterize sufficient observations for impact estimation. Learning an unknown propagator and improving execution through its estimate are studied by \citet{neumanzhang2023} and \citet{neumanstockingerzhang2023}. Our comparison concerns the execution decision itself. We optimize calibration separately under cost and tape observations, then determine the episode requirements for a common regret tolerance and confidence level.

Our main contributions are as follows. The first result establishes a strict information advantage after calibration design.
The price contribution to realized cost integrates price levels against the execution rate. Integration by parts expresses the same contribution through price increments weighted by the quantity remaining to be executed. This weight is largest at the start of execution, when the recovery parameter has had little time to affect prices, and vanishes once trading ends. The completed tape preserves the timing of the price response throughout execution and recovery. With a positive recovery window, it retains information that the cost summary misses for every admissible calibration schedule, including the schedule that maximizes cost information. Here $C$ refers to observing the realized execution cost of an order, and $CY$ to observing that cost together with the completed price tape. Writing $J_C^\star$ and $J_{CY}^\star$ for the largest information obtainable from one episode after optimizing calibration separately under the two observations gives
\[
0<J_C^\star<J_{CY}^\star<\infty.
\]
The inequality holds even with no extra disturbance in realized cost. A numerical example quantifies the optimized information ratio and its dependence on the recovery window.

Our second result determines how many calibration episodes are needed to select a schedule within a prescribed execution regret tolerance at the required confidence level. The additional information in each completed tape improves estimation of the recovery law, helping the learner choose trading times that keep execution cost close to the optimum. On a regular recovery model, an attainable procedure and a matching minimax lower bound determine the exact first order count of episodes budgeted in advance at fixed confidence. The ratio of tape to cost episode counts converges to $J_C^\star/J_{CY}^\star<1$. Allowing the procedure to choose its stopping time from the data gives the same first order constant for its worst case expected count. Longer recovery windows increase optimized tape information and lower the asymptotic episode requirement on a regular recovery model.

To connect these calibration requirements to recorded price data, we study tapes observed at finitely many times during execution and recovery. Dense observation grids recover the continuum information constants, and known, parameter independent covariance perturbations within an explicit radius preserve their strict order.

The remainder of the paper is organized as follows. Section~\ref{sec:bounded-decisions} defines the execution objective and relates parameter estimation error to execution regret. Section~\ref{sec:physical-feedback} specifies the cost and tape observations generated by that model. Section~\ref{sec:optimized-information} establishes the optimized information gain. Section~\ref{sec:minimax-separation} constructs an estimator of the recovery parameter and derives the fixed budget complexity and its extension to adaptive stopping. Section~\ref{sec:robustness} treats finite observations and covariance perturbations, followed by the conclusion.

\section{AMM Execution and Recovery Model}
\label{sec:bounded-decisions}

We consider an order of size $Q>0$ to be executed over a fixed interval $[0,T]$, where $T>0$. An execution schedule $v$ specifies the trading rate $v(t)$, measured in units of the asset per unit time. The total quantity traded is $Q$, and the rate cannot exceed $R$ times the average rate $Q/T$, where $R>1$. The admissible schedules form the set
\[
\Vset
=
\left\{
v\in L^\infty[0,T]:
0\leq v(t)\leq \frac{RQ}{T}\ \text{a.e.},
\quad
\int_0^T v(t)\,dt=Q
\right\}.
\]
A calibration schedule specifies how an order is executed to learn how the pool price recovers after trading. We optimize this schedule to maximize the information about the unknown recovery parameter obtained from each calibration episode. We then use the estimated recovery law to select a recommended schedule for subsequent execution. This schedule minimizes execution cost under the estimated law. Both calibration schedules and recommended schedules satisfy the same quantity, horizon and trading rate constraints.

Trading displaces the pool price, and arbitrage and liquidity adjustment gradually reduce this displacement. We use a local linear approximation of pool and reference prices around a fixed benchmark and measure monetary costs in units of that benchmark price. In this approximation, marginal log price differences represent price differences in these units to first order. Integrating this displacement against the trading rate defines execution cost in the local model. Within a fixed liquidity regime, we represent recovery by a positive mixture of exponential responses.

The parameter $\beta$ is a recovery rate. For a mode with rate $\beta$, the fraction of its initial price impact remaining after an elapsed time $u$ is $e^{-\beta u}$. Larger values of $\beta$ describe faster recovery. The unknown recovery law is represented by a positive measure $\zeta$, which assigns impact weights to the different recovery rates. Its total weight determines the overall impact scale. We assume that $\zeta$ is nonzero and finite, with support in
\[
I_\beta=[\underline\beta,\overline\beta],
\qquad
0<\underline\beta<\overline\beta<\infty.
\]
The recovery kernel combines these responses,
\[
G_\zeta(u)
=
\int_{I_\beta}e^{-\beta u}\,\zeta(d\beta),
\qquad u\geq0.
\]
It gives the price impact that remains after a time lag $u$ per unit of earlier trading. In particular, $G_\zeta(|t-s|)$ describes the impact remaining between trades at times $s$ and $t$. For a schedule $v\in\Vset$, the resulting execution cost due to transient impact is
\[
C_\zeta(v)
=
\frac12
\int_0^T\int_0^T
G_\zeta(|t-s|)v(t)v(s)\,dt\,ds.
\]
The product $v(t)v(s)$ weights this interaction by the trading rates at the two times. The factor $1/2$ accounts for the two appearances of each pair in the symmetric integral \citep{alfonsischied2013,baudechallettoke2026}. Proportional fees and a common permanent price impact contribute the same cost to every schedule with total quantity $Q$, so they do not affect the optimal allocation across time.

\begin{proposition}[Unique optimal execution]
\label{prop:bounded-energy}
For every nonzero positive recovery law $\zeta$, the map $v\mapsto C_\zeta(v)$ is strictly convex on $\Vset$ and has a unique minimizer $v_\zeta^\star$.
\end{proposition}

The proof is in Appendix~\ref{proof:optimal-execution}. Proposition~\ref{prop:bounded-energy} gives a unique best schedule for each recovery law. If that law were known, it would determine how to allocate the order over time.

In the learning problem, the law is unknown and must be inferred from calibration data. We describe this uncertainty through a known family indexed by an unknown scalar parameter $\theta$. Let $K$ be a compact parameter interval with nonempty interior. Known continuous functions $g$ and $h$ specify the baseline recovery weights and how those weights change with $\theta$. The recovery measure has an affine density,
\begin{samepage}
\[
\begin{gathered}
g,h\in C(I_\beta),
\qquad
h\neq0,
\qquad
g_\theta=g+\theta h,\\
\zeta_\theta(d\beta)=g_\theta(\beta)\,d\beta,
\qquad \theta\in K,
\end{gathered}
\]
\[
\inf_{(\theta,\beta)\in K\times I_\beta}g_\theta(\beta)>0,
\qquad
\int_{I_\beta}h(\beta)\,d\beta=0.
\]
\end{samepage}
When $\zeta_\theta(d\beta)=g_\theta(\beta)\,d\beta$, we use $G_{g_\theta}$, $C_{g_\theta}$, and $v_{g_\theta}^\star$ for the corresponding recovery kernel, execution cost, and optimal schedule. The zero integral condition on $h$ keeps the initial impact scale
\[
M_0=G_{g_\theta}(0)=\int_{I_\beta}g_\theta(\beta)\,d\beta
\]
unchanged as $\theta$ varies. The parameter changes the weights assigned to different recovery speeds. For each possible value of $\theta$, let $v_\theta^\star=v_{g_\theta}^\star$ be the schedule with the lowest execution cost under that recovery law. It is the reference against which we evaluate a schedule selected from calibration data. For any feasible selected schedule $v$, define its normalized execution regret by
\[
\mathcal L_\theta(v)
=
\frac{C_{g_\theta}(v)-C_{g_\theta}(v_\theta^\star)}{M_0Q^2}.
\]
The numerator is the additional execution cost of using $v$ instead of the optimal schedule for the true parameter. Dividing by $M_0Q^2$ expresses this cost relative to the impact scale and order size. The calibration procedure must keep this regret small.

To determine how accurately the recovery parameter must be learned, we study how the optimal trading schedule changes when that parameter changes. The following regularity conditions allow us to quantify the resulting execution cost.

The schedule measure
\[
\mu_\theta^\star(dt)=v_\theta^\star(t)\,dt
\]
records the quantity executed over each time interval. The same recovery kernel that determines execution cost also measures the effect of moving trading volume across time. We use $v$ for an execution rate and the Greek letters $\mu$ and $\omega$ for arbitrary finite signed measures on $[0,T]$. Define the bilinear form
\[
\mathcal B_\theta(\mu,\omega)
=
\int_{[0,T]^2}G_{g_\theta}(|t-s|)\,\mu(dt)\omega(ds).
\]
For nonnegative measures $\mu$ and $\omega$ representing two groups of trades, $\mathcal B_\theta(\mu,\omega)$ is their cross contribution to execution cost under the recovery law $\zeta_\theta$. A change between feasible schedules adds trading volume at some times and removes the same quantity at others. For such a signed change $\omega$, the quantity $\frac12\mathcal B_\theta(\omega,\omega)$ is the quadratic term in the resulting cost change. At a reference parameter $\theta_0\in K$, we measure the size of these reallocations using the norm
\[
\|\omega\|_{\theta_0}^2=\mathcal B_{\theta_0}(\omega,\omega).
\]
Let $\mathcal E_{\theta_0}$ be the completion of the finite signed measures satisfying $\omega([0,T])=0$ under this norm. The completion includes limits of sequences that become arbitrarily close in this norm. It provides a common space for comparing optimal allocations and taking their derivatives with respect to $\theta$.
Moving region boundaries can contribute Dirac masses to the schedule derivative, so this derivative is naturally represented by a signed measure.

\begin{definition}[Regular recovery model]
\label{def:regular-chart}
The recovery family is regular if, for every $\theta_0\in K$, the map
\[
\theta\longmapsto\mu_\theta^\star-\mu_{\theta_0}^\star
\]
is $C^1$ into $\mathcal E_{\theta_0}$. Its derivative
\[
\dot\mu_\theta
=
\frac{d}{d\theta}\mu_\theta^\star
\]
must have zero total mass and be nonzero for every $\theta\in K$. The optimizers must also satisfy the spatial regularity conditions stated at the beginning of Appendix~\ref{app:optimizer-regularity}.
\end{definition}

Definition~\ref{def:regular-chart} means that small changes in the recovery parameter lead to smooth changes in the preferred timing of trades, measured in the norm above. The requirement $\dot\mu_\theta\neq0$ ensures that the recovery parameter affects the optimal schedule at first order, giving strictly positive decision curvature. The spatial conditions keep the pattern of trading regions stable and control how their boundaries and the trading rates within the free regions vary with the parameter. Together, these conditions allow the next proposition to quantify the execution cost of a small parameter estimation error. Appendix~\ref{proof:regular-family} constructs a positive recovery family satisfying these conditions. Appendix~\ref{proof:decision-curvature} proves the uniform equivalence of the induced norms on compact parameter intervals.

\begin{proposition}[Quadratic regret expansion]
\label{prop:decision-curvature}
On every regular one parameter recovery model, let $a(\theta)$ denote the decision curvature associated with the schedule derivative. For a parameter displacement $t\to0$,
\[
\boxed{
\mathcal L_\theta(v_{\theta+t}^\star)
=
\frac12a(\theta)t^2+o(t^2)
}
\]
uniformly on compact parameter intervals within the regular model, with
\[
a(\theta)
=
\frac{
\mathcal B_\theta(\dot\mu_\theta,\dot\mu_\theta)
}{
M_0Q^2
}
>0.
\]
\end{proposition}

The proof is in Appendix~\ref{proof:decision-curvature}. Suppose the recovery parameter is estimated by a value $\widetilde\theta$ in the regular parameter interval and the schedule $v^\star_{\widetilde\theta}$ is selected. The parameter estimation error is then $t=\widetilde\theta-\theta$, and for small errors Proposition~\ref{prop:decision-curvature} gives $\mathcal L_\theta(v^\star_{\widetilde\theta})\approx\frac12a(\theta)(\widetilde\theta-\theta)^2$. The curvature $a(\theta)$ therefore converts the accuracy of a recovery estimate into execution regret. Section~\ref{sec:minimax-separation} uses this relation to determine how many calibration episodes are needed for a prescribed regret tolerance and confidence level.

\section{Cost and Completed Price Tape Observations}
\label{sec:physical-feedback}

Section~\ref{sec:bounded-decisions} defines the execution cost and optimal schedule for each recovery law and specifies a known family $\zeta_\theta$ with an unknown parameter $\theta$. We now describe the calibration data used to learn this parameter. Each episode provides either its realized cost or that cost together with the price trajectory over execution and recovery.

Fix a recovery window of length $U>0$ and the affine family $g_\theta=g+\theta h$ from Section~\ref{sec:bounded-decisions}. Each episode consists of execution on $[0,T]$ followed by recovery on $[T,T+U]$. Both sets of observations become available at episode close, $T+U$. A longer recovery window also lengthens the episode, so we compare episode counts at a prescribed $U$.

Let $Y_v^{\mathrm{raw}}$ denote the pool marginal log price displacement relative to the external reference price, and let $C_v^{\mathrm{raw}}$ denote realized execution cost in this local model. For a fixed trading profile $v/Q$, mean price impact scales linearly with order size, while expected impact cost scales quadratically. We therefore use the normalized observations
\[
\overline Y_v
=
\frac{Y_v^{\mathrm{raw}}}{Q},
\qquad
\overline C_v
=
\frac{C_v^{\mathrm{raw}}}{Q^2}.
\]
We transform the covariance by the same scaling, so this change of coordinates preserves statistical information. We omit the bars below. The volatility $\sigma$, covariance kernel $\mathsf K$, and cost disturbance scale $\tau$ all refer to these normalized coordinates.

For a recovery parameter $\theta$ and a calibration schedule $v\in\Vset$, let $m_{\theta,v}(t)$ denote the expected normalized pool price displacement at time $t$. Trading an amount $v(s)\,ds$ at time $s$ contributes $G_{g_\theta}(t-s)v(s)\,ds/Q$ to this mean at time $t\geq s$. Adding the contributions from all trades already executed gives
\[
m_{\theta,v}(t)
=
\frac1Q
\int_0^{t\wedge T}
G_{g_\theta}(t-s)v(s)\,ds,
\qquad
0\leq t\leq T+U.
\]
During execution, the integral includes trades up to the observation time $t$. After $T$, no further trades occur and the impact of the completed order continues to decay. To measure how expected prices respond to the recovery parameter, define the mean sensitivity
\[
r_v(t)=\frac{\partial m_{\theta,v}(t)}{\partial\theta}.
\]
Since $g_\theta=g+\theta h$, this derivative is independent of $\theta$ and is obtained by replacing $g_\theta$ with $h$ in the recovery kernel integral.

Let $W$ be standard Brownian motion and $\sigma$ a known deterministic volatility function. The price noise is
\[
X(t)
=
\int_0^t\sigma(s)\,dW(s),
\qquad
0<\underline\sigma\leq\sigma(t)\leq\overline\sigma<\infty.
\]
Price noise at different times is correlated because later prices retain earlier noise shocks. Its covariance kernel is
\[
\mathsf K(s,t)
=\operatorname{Cov}(X(s),X(t))
=
\int_0^{s\wedge t}\sigma(u)^2\,du.
\]
The completed price tape is
\[
Y_v(t)
=
m_{\theta,v}(t)+X(t),
\qquad
0\leq t\leq T+U.
\]
The cost functional converts a normalized price path into a single cost summary. It weights the price at each time by the fraction of the order executed at that time. For a path $f$, define
\[
L_vf
=
\frac1Q\int_0^T v(t)f(t)\,dt.
\]
Applying this functional to the observed tape gives the price contribution to realized cost. Including the independent accounting disturbance, the cost record is
\[
C_v
=
L_vY_v+\tau Z,
\qquad
Z\sim N(0,1),
\qquad
\tau\geq0,
\]
where $Z$ is independent of $W$. In the main case $\tau=0$, realized cost is a functional of the tape itself. A positive $\tau$ represents an additional accounting disturbance in realized cost. Different calibration episodes use independent copies of the price process and, when present, $Z$.

Under cost feedback, indexed by $E=C$, the learner only observes the scalar cost record $C_v$. Under completed tape feedback, indexed by $E=CY$, the learner observes the same cost record together with the entire price path $\{Y_v(t):0\leq t\leq T+U\}$.

For a fixed calibration schedule $v$, the expected cost record satisfies
\[
\mathbb E_\theta C_v
=L_vm_{\theta,v}
=\frac{C_{g_\theta}(v)}{Q^2}.
\]
For the first equality, $L_v$ has deterministic execution weights. Taking the expectation of the cost record gives
\[
\begin{aligned}
\mathbb E_\theta C_v
&=\mathbb E_\theta[L_vY_v+\tau Z]\\
&=\frac1Q\int_0^T v(t)\mathbb E_\theta[Y_v(t)]\,dt
+\tau\mathbb E[Z]\\
&=L_vm_{\theta,v}.
\end{aligned}
\]
For the second equality, substituting the mean price response gives
\[
\begin{aligned}
L_vm_{\theta,v}
&=\frac1{Q^2}\int_0^T\int_0^t
G_{g_\theta}(t-s)v(s)v(t)\,ds\,dt\\
&=\frac1{2Q^2}\int_0^T\int_0^T
G_{g_\theta}(|t-s|)v(s)v(t)\,ds\,dt\\
&=\frac{C_{g_\theta}(v)}{Q^2}.
\end{aligned}
\]
In this second calculation, the second equality replaces the integral over ordered trade times by half the symmetric integral. The identity $\mathbb E_\theta C_v=C_{g_\theta}(v)/Q^2$ connects the observed cost record to the execution objective in Section~\ref{sec:bounded-decisions}. Calibration data therefore provide noisy observations of the same normalized execution cost used to evaluate trading schedules.

The price contribution to realized cost is $L_vY_v=L_vm_{\theta,v}+L_vX$. For a fixed recovery parameter and calibration schedule, the mean term is deterministic. Let $V_v$ denote the variance of this cost contribution due to price fluctuations. Then
\[
\begin{aligned}
V_v
&=\operatorname{Var}_\theta(L_vY_v)
=\operatorname{Var}(L_vX)\\
&=\frac1{Q^2}\int_0^T\sigma(s)^2
\left(\int_s^T v(t)\,dt\right)^2ds.
\end{aligned}
\]
The quantity $\int_s^T v(t)\,dt$ is the order volume remaining at time $s$. A shock to the Brownian price noise at time $s$ persists in all later prices, so it changes the cost of every trade still to be executed. The independent accounting disturbance contributes variance $\tau^2$, giving $\operatorname{Var}_\theta(C_v)=V_v+\tau^2$.
To measure information about $\theta$, we measure deterministic changes in the mean tape relative to the correlated price noise. The appropriate Hilbert space is the Cameron--Martin space $\Hcm$. Writing $\operatorname{AC}$ for the absolutely continuous functions, its set and norm are
\[
\begin{gathered}
\Hcm
=\left\{f\in\operatorname{AC}([0,T+U]):
f(0)=0,\quad \dot f/\sigma\in L^2([0,T+U])\right\},\\
\|f\|_{\Hcm}^2
=\int_0^{T+U}\frac{\dot f(t)^2}{\sigma(t)^2}\,dt.
\end{gathered}
\]
An element $f\in\Hcm$ represents a deterministic change in expected normalized pool prices. The space contains all such changes satisfying the conditions above, and its norm measures changes in expected price increments relative to volatility. The recovery family generates the particular direction $r_v\in\Hcm$, since $m_{\theta',v}-m_{\theta,v}=(\theta'-\theta)r_v$ for a fixed calibration schedule.

A mean price change $f$ changes the expected cost record by $L_vf$, which weights the price changes by the execution rate $v(t)/Q$. Since $L_v$ is a bounded linear functional on $\Hcm$, the Riesz representation theorem gives a unique function $k_{L,v}$, determined by the calibration schedule and the noise covariance, satisfying
\[
L_vf=\langle f,k_{L,v}\rangle_{\Hcm},
\qquad
\|k_{L,v}\|_{\Hcm}^2=V_v.
\]
For the recovery direction $r_v$, the quantity $L_vr_v$ is the sensitivity of the expected cost record to $\theta$. Price responses at different times can offset one another in this weighted summary, while the completed tape retains their timing. Appendix~\ref{proof:physical-information} verifies boundedness and computes the representing function.

Fisher information measures how well one calibration episode distinguishes nearby recovery parameters in the presence of price noise. For a given schedule, a larger value supports more precise estimation of the recovery law. The following proposition computes this information from the cost record and from the completed price tape. The Gaussian trajectory and summary comparison in \citet[Example~7]{lietal2024trajectory} gives the statistical basis for these formulas under bounded execution and the shared covariance above.

\begin{proposition}[Fisher information]
\label{prop:physical-information}
Under the observation model of Section~\ref{sec:physical-feedback}, the Fisher information in one completed calibration episode under cost and completed tape feedback is, respectively,
\[
J_C(v)
=
\frac{(L_vr_v)^2}{V_v+\tau^2},
\qquad
J_{CY}(v)
=
\|r_v\|_{\Hcm}^2.
\]
When $\tau=0$, the completed tape determines the cost record through $C_v=L_vY_v$. When $\tau>0$, the residual $C_v-L_vY_v=\tau Z$ has a distribution independent of $\theta$. In both cases, observing cost together with the tape gives the same information about $\theta$ as observing the tape itself. If $V_v>0$, then
\[
J_{CY}(v)-J_C(v)
=
\left(
\|r_v\|_{\Hcm}^2
-
\frac{(L_vr_v)^2}{V_v}
\right)
+
\frac{
(L_vr_v)^2\tau^2
}{
V_v(V_v+\tau^2)
}.
\]
\end{proposition}

The proof is in Appendix~\ref{proof:physical-information}. The expressions for $J_C(v)$ and $J_{CY}(v)$ quantify the information provided by the two observations at the same calibration schedule. Their difference separates two sources of the tape advantage. The first term measures information in the price response that is lost when the trajectory is reduced to a weighted cost summary. The second term measures the further loss caused by an independent accounting disturbance in the cost record.

When $\tau=0$, cost feedback retains the projection of the mean sensitivity $r_v$ onto the cost direction $k_{L,v}$. Its Fisher information is the squared Cameron--Martin norm of this projection, $J_C(v)=\|\operatorname{Proj}_{k_{L,v}}r_v\|_{\Hcm}^2$. The completed tape retains the full mean sensitivity, whose squared norm is $J_{CY}(v)$. For $r_v\neq0$, let $\alpha_v$ be the angle between $r_v$ and $k_{L,v}$. The fraction of information retained by cost is
\[
\boxed{
\frac{J_C(v)}{J_{CY}(v)}
=
\cos^2\alpha_v
}
\]
and
\[
J_{CY}(v)-J_C(v)
=
\left\|
r_v-\operatorname{Proj}_{k_{L,v}}r_v
\right\|_{\Hcm}^2.
\]
The orthogonal component captures changes in the timing and shape of the expected price response that leave the expected cost record unchanged. Its squared norm is the additional information provided by the completed tape. This projection is the Gaussian form of the conditional score identity \citep{pollard2012information}.

\section{Optimal Calibration Design and Information Gain}
\label{sec:optimized-information}

The choice of calibration schedule determines how strongly the observed cost or price tape responds to changes in recovery. We use this freedom to estimate the recovery law more precisely, so that the quantity of a subsequent order can be allocated across time to minimize execution cost under the estimated model. Since the mean family is affine and covariance is known, each $J_E(v)$ is known before observing any episodes. Let $J_E^\star$ denote the largest information obtainable from one admissible calibration schedule,
\[
J_E^\star
=
\sup_{v\in\Vset}J_E(v),
\qquad
E\in\{C,CY\}.
\]
Both suprema are attained, so each observation model has a calibration schedule that maximizes its information about recovery.

\begin{theorem}[Strict information gain]
\label{thm:strict-information}
Under the observation model of Section~\ref{sec:physical-feedback}, let $g,h\in C(I_\beta)$ with $h\neq0$, $\int_{I_\beta}h=0$, and $g+\theta h$ uniformly positive on $K\times I_\beta$. For every recovery window $U>0$,
\[
\boxed{
0<J_C^\star<J_{CY}^\star<\infty.
}
\]
\end{theorem}

The proof is in Appendix~\ref{proof:strict-information}. The cost summary retains one projection of the price response. During recovery, the tape records a changing response that lies outside this projection. This additional information remains available even for the calibration schedule that maximizes cost information, so optimizing the two observation models preserves the strict advantage of the tape.

Fix the same volatility function $\sigma$ on $[0,T+U_{\max}]$ and vary only the end of observation. Let $J_{CY,U}^{\star}$ denote the optimized tape information over $[0,T+U]$.

\begin{corollary}[Longer recovery windows]
\label{cor:recovery-horizon}
For $0<U_1<U_2\leq U_{\max}$, the optimized information constants satisfy
\[
\boxed{
J_C^\star<J_{CY,U_1}^\star<J_{CY,U_2}^\star.
}
\]
Consequently, $J_C^{\star}/J_{CY,U}^{\star}$ is strictly decreasing in the recovery horizon.
\end{corollary}

The proof is in Appendix~\ref{proof:recovery-horizon}. The recovery window therefore controls how much information can be collected in each episode after calibration design.

The following example quantifies the information comparison in Theorem~\ref{thm:strict-information} and its dependence on the recovery window.\footnote{\raggedright The calculation code, saved numerical results and analytical details are available at \url{https://github.com/Y1Williams/completed-price-tape}. An interactive demonstration is available at \url{https://y1williams.github.io/completed-price-tape/}.} Set $T=Q=\sigma=1$, $R=2$, and $\tau=0$, and consider
\[
g_\theta(\beta)
=\frac23\left[1+\theta\frac{5-4\beta}{3}\right],
\qquad \beta\in[1/2,2],\qquad |\theta|\leq1/2.
\]
\begin{figure}[!htbp]
\centering
\begin{minipage}[c]{0.53\linewidth}
\centering
\includegraphics[width=\linewidth]{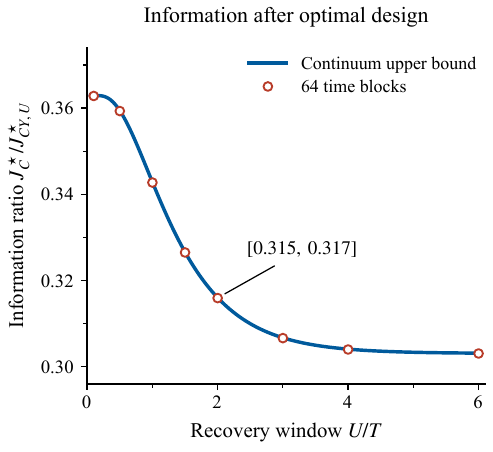}
\end{minipage}\hfill
\begin{minipage}[c]{0.43\linewidth}
The density has total mass one, and both information criteria are independent of $\theta$. Figure~\ref{fig:physical-information} compares the information obtained when cost feedback and completed tape feedback each use their own optimal calibration schedule. At $U/T=2$, the optimized cost to tape information ratio is approximately $0.316$. The ratio decreases as the recovery window grows, showing how observing more of the price recovery increases the information available from each calibration order. Recovery integrals are evaluated by Gaussian quadrature.
\end{minipage}
\caption{Optimized cost to tape information ratio as a function of the recovery window. The blue curve evaluates an upper bound for the ratio over the continuous control class. Circles show numerical ratios from separate optimization on 64 time intervals. The bracket shows the numerically evaluated bounds at $U/T=2$, rounded outwards to three decimal places.}
\label{fig:physical-information}
\end{figure}
\FloatBarrier

Section~\ref{sec:minimax-separation} shows that, on regular recovery models, these optimized information levels govern the number of calibration episodes required to select an execution schedule with a prescribed regret tolerance and confidence level.

\section{Minimax Calibration Episode Complexity}
\label{sec:minimax-separation}

We first ask how many calibration episodes must be budgeted in advance. Fix a regret tolerance $\eps>0$ and an error probability $\delta\in(0,1/2)$. After collecting its data, the procedure returns a feasible schedule $\widehat v$ with the uniform guarantee
\[
\sup_{\theta\in K}
\Pr_\theta
\left\{
\mathcal L_\theta(\widehat v)>\eps
\right\}
\leq\delta.
\]
Let $N_E^{\mathrm{fix}}(\eps,\delta;K)$ be the smallest number of completed calibration episodes, fixed before observing the data, that allows a procedure under observation model $E$ to meet the execution regret tolerance $\eps$ with confidence at least $1-\delta$ for every $\theta\in K$. Calibration schedules may be chosen using previously completed episodes.

One way to meet this requirement is to estimate the recovery parameter from the calibration episodes and select the optimal schedule for the estimate. The regret of the selected schedule then depends on the parameter estimation error, so we need the distribution of that error after $n$ episodes.

Fix a calibration schedule $v$, and let $m_{0,v}$ denote the known baseline mean. The cost record satisfies $C_v\sim N(L_vm_{0,v}+\theta L_vr_v,V_v+\tau^2)$. Expanding its Gaussian log likelihood $\ell_{C,v}(\theta)$ identifies the statistic $S_{C,v}$ as the coefficient of $\theta$:
\[
\begin{aligned}
\ell_{C,v}(\theta)
&=-\frac{\{C_v-L_vm_{0,v}-\theta L_vr_v\}^{2}}{2(V_v+\tau^{2})}
+\text{a term independent of }\theta\\
&=\theta\underbrace{\frac{L_vr_v}{V_v+\tau^{2}}\{C_v-L_vm_{0,v}\}}_{S_{C,v}}
-\frac{\theta^{2}}{2}J_C(v)
+\text{a term independent of }\theta .
\end{aligned}
\]
For the tape, apply the same expansion to independent price increments. At observation times $0=t_{H,1}<\cdots<t_{H,H}=T+U$, define $\Delta_jf=f(t_{H,j})-f(t_{H,j-1})$ and the noise variance $q_j=\int_{t_{H,j-1}}^{t_{H,j}}\sigma(t)^2\,dt$ for $j=2,\ldots,H$. The centered increments satisfy $\Delta_j(Y_v-m_{0,v})\sim N(\theta\Delta_jr_v,q_j)$. Their joint log likelihood is
\[
\begin{aligned}
\ell_{H,v}(\theta)
={}&\theta\sum_{j=2}^{H}\frac{\Delta_jr_v}{q_j}\Delta_j(Y_v-m_{0,v})\\
&-\frac{\theta^2}{2}\sum_{j=2}^{H}\frac{(\Delta_jr_v)^2}{q_j}
+\text{a term independent of }\theta .
\end{aligned}
\]
Each increment is weighted by its sensitivity divided by its noise variance. For a fixed calibration schedule, as the largest observation interval tends to zero, the coefficient of $\theta$ converges in $L^2$ under each fixed parameter value to the continuous tape statistic. Writing $\dot r_v$ for the time derivative of $r_v$, we obtain
\[
S_{CY,v}
=\int_0^{T+U}\frac{\dot r_v(t)}{\sigma(t)^2}\,d\{Y_v(t)-m_{0,v}(t)\}.
\]
The cost residual $C_v-L_vY_v=\tau Z$ is independent of the tape and its distribution is independent of $\theta$, so this statistic also applies to the joint observation $CY$. Under either observation model, $J_E(v)$ is known and likelihood ratios depend on the data only through $S_{E,v}$. Thus $S_{E,v}$ is sufficient for $\theta$. Substituting the observation model gives its Gaussian distribution.
\[
S_{C,v}
=\theta J_C(v)
+\frac{L_vr_v}{V_v+\tau^2}(L_vX+\tau Z),
\]
\[
S_{CY,v}
=\theta J_{CY}(v)
+\int_0^{T+U}\frac{\dot r_v(t)}{\sigma(t)}\,dW(t).
\]
The noise $L_vX+\tau Z$ is Gaussian with mean zero and variance $V_v+\tau^2$, and the stochastic integral has a deterministic integrand for a fixed calibration schedule. The random term in each statistic is therefore Gaussian with mean zero and variance $J_E(v)$, so
\[
S_{E,v}\sim N\{\theta J_E(v),J_E(v)\}.
\]
The statistic $S_{E,v}$ varies with the observed data, while $J_E(v)$ is known for the chosen schedule.

For each observation model, select a calibration schedule $v_E^\star$ that provides the largest information per episode. Execute this schedule in $n$ independent calibration episodes and compute $S_{E,v_E^\star,i}$ from episode $i$. Independence gives $\sum_{i=1}^nS_{E,v_E^\star,i}\sim N(n\theta J_E^\star,nJ_E^\star)$, so dividing by $nJ_E^\star$ gives an unbiased estimator of the recovery parameter,
\[
\widehat\theta_n
=\frac{\sum_{i=1}^nS_{E,v_E^\star,i}}{nJ_E^\star},
\qquad
\widehat\theta_n-\theta
\sim N\!\left(0,\frac1{nJ_E^\star}\right).
\]
The denominator is the total information supplied by the $n$ episodes. More information per episode reduces the estimation variance.

Under the regularity conditions of the following theorem, this estimator yields a feasible execution recommendation. Project $\widehat\theta_n$ onto the larger compact regular interval to obtain $\widetilde\theta_n$, and choose $\widehat v=v_{\widetilde\theta_n}^\star$. This keeps the estimated recovery density positive and the recommended schedule within the model. For a small parameter estimation error, Proposition~\ref{prop:decision-curvature} gives
\[
\mathcal L_\theta(v_{\widetilde\theta_n}^{\star})
\approx\frac12a(\theta)(\widetilde\theta_n-\theta)^2.
\]
On the event where the parameter estimation error is small enough to guarantee the prescribed regret tolerance, $\widehat\theta_n$ lies in the larger interval for sufficiently small tolerances. Projection then leaves it unchanged, so $\widetilde\theta_n=\widehat\theta_n$. The Gaussian error distribution determines the probability of this event and hence the number of episodes sufficient for the required confidence. The following theorem gives the exact leading budget and establishes its minimax optimality.

To state the leading term of the minimum fixed budget $N_E^{\mathrm{fix}}(\eps,\delta;K)$, let $a_K^\star$ denote the largest decision curvature on $K$,
\[
a_K^\star
=
\sup_{\theta\in K}a(\theta)
\]
and let $z_p=\Phi^{-1}(p)$ be the standard normal quantile.

\begin{theorem}[Minimax episode complexity]
\label{thm:minimax-orders}
Assume that $K$ lies in the interior of a larger compact interval on which Definition~\ref{def:regular-chart} holds. For every fixed $\delta\in(0,1/2)$,
\[
\boxed{
\lim_{\eps\downarrow0}
\eps N_E^{\mathrm{fix}}(\eps,\delta;K)
=
\frac{
a_K^\star z_{1-\delta/2}^2
}{
2J_E^\star
}.
}
\]
Consequently,
\[
\boxed{
\lim_{\eps\downarrow0}
\frac{
N_{CY}^{\mathrm{fix}}(\eps,\delta;K)
}{
N_C^{\mathrm{fix}}(\eps,\delta;K)
}
=
\frac{J_C^\star}{J_{CY}^\star}
<1.
}
\]
\end{theorem}

The proof is in Appendix~\ref{proof:minimax-orders}. At the same confidence level and tolerance for additional execution cost, completed tape feedback requires asymptotically fewer calibration episodes than cost feedback. The lower bound applies to every admissible procedure, including procedures that choose each calibration schedule from previously completed episodes. For such schedules $v_1,\ldots,v_n$, the cumulative Fisher information satisfies
\[
\mathcal I_{E,n}=\sum_{i=1}^nJ_E(v_i)\leq nJ_E^\star.
\]
Locally, the parameter values for which a single recommended schedule meets a small regret tolerance lie within a short interval. Together with this bound on cumulative information, this restriction yields the matching minimax lower bound.

We go a step further by allowing the procedure to use the accumulated evidence to decide when calibration is complete. After each completed episode, it may collect another episode or stop and recommend an execution schedule. The resulting count $\mathcal T$ depends on the observed data. We denote the smallest worst case expected count by $N_E^{\mathrm{seq}}(\eps,\delta;K)$,
\[
N_E^{\mathrm{seq}}(\eps,\delta;K)
=
\inf_{(\mathcal T,\widehat v)}
\sup_{\theta\in K}\mathbb E_\theta[\mathcal T].
\]
The infimum ranges over stopping rules and recommendations satisfying the same uniform regret guarantee.

\begin{corollary}[Adaptive stopping]
\label{cor:adaptive-stopping}
Under the conditions of Theorem~\ref{thm:minimax-orders},
\[
\lim_{\eps\downarrow0}\eps N_E^{\mathrm{seq}}(\eps,\delta;K)
=\frac{a_K^\star z_{1-\delta/2}^2}{2J_E^\star},
\qquad E\in\{C,CY\},
\]
and
\[
\lim_{\eps\downarrow0}
\frac{N_{CY}^{\mathrm{seq}}(\eps,\delta;K)}{N_C^{\mathrm{seq}}(\eps,\delta;K)}
=\frac{J_C^\star}{J_{CY}^\star}<1.
\]
\end{corollary}

The proof is in Appendix~\ref{proof:adaptive-stopping}. Allowing the procedure to decide from the data when to stop preserves the same optimal first order constants for the worst case expected episode count. At fixed confidence, the ratio of tape to cost episode counts therefore converges to $J_C^\star/J_{CY}^\star<1$ as the execution tolerance tends to zero.

We can also make the episode cost of a stronger confidence requirement explicit. After taking the high accuracy limit, we let the allowed failure probability $\delta$ decrease. The normal quantile satisfies
\[
z_{1-\delta/2}^2=2\log(1/\delta)+o\{\log(1/\delta)\}.
\]
Applying this expansion to the two budget criteria gives
\[
\lim_{\delta\downarrow0}\lim_{\eps\downarrow0}
\frac{\eps N_E^b(\eps,\delta;K)}{\log(1/\delta)}
=\frac{a_K^\star}{J_E^\star},
\qquad b\in\{\mathrm{fix},\mathrm{seq}\}.
\]
The coefficient $a_K^\star/J_E^\star$ combines the sensitivity of the execution decision with the information supplied by calibration. A more sensitive execution decision requires more precise learning, while a more informative observation reduces the number of episodes needed. The high confidence expression separates the effects of the execution tolerance through $1/\eps$, the confidence requirement through $\log(1/\delta)$, and the observation model through this coefficient.

\section{Finite Tape Observations and Covariance Robustness}
\label{sec:robustness}

The preceding results use a continuous price trajectory. In practice, prices are recorded at discrete times during execution and recovery. We now show that sufficiently frequent recording over the same period $[0,T+U]$ preserves the optimized information advantage. Let $H$ be the number of recorded prices, with observation times
\[
0=t_{H,1}<\cdots<t_{H,H}=T+U.
\]
As the grid is refined, retain all existing observation times and let the largest gap between consecutive times tend to zero. Omitting the deterministic observation at time zero, let $K_H$ be the covariance matrix of the price noise at $t_{H,2},\ldots,t_{H,H}$, with entries $\mathsf K(t_{H,i},t_{H,j})$ for $i,j=2,\ldots,H$. Choose discrete cost functionals $L_{v,H}$ that converge to $L_v$ uniformly over the control class and the Cameron--Martin unit ball. The cost block is generated from the same tape noise through $L_{v,H}$, together with the term $\tau Z$ when $\tau>0$. Write $J_{E,H}(v)$ for the Fisher information under these finite observations and $J_{E,H}^\star=\sup_{v\in\Vset}J_{E,H}(v)$ for its optimized value.

\begin{proposition}[Finite tape observations]
\label{prop:finite-tape}
For these cost approximations and sampling grids,
\[
J_{E,H}(v)\longrightarrow J_E(v)
\]
uniformly over all admissible calibration schedules. Consequently,
\[
J_{E,H}^\star\longrightarrow J_E^\star.
\]
There is a finite $H_0$ such that
\[
J_{CY,H}^\star>J_{C,H}^\star
\]
for every $H\geq H_0$.
\end{proposition}

The proof is in Appendix~\ref{proof:finite-tape}. The optimized information advantage is thus attained by finitely sampled tapes once the observation grid is sufficiently fine.

Sampled prices may contain independent Gaussian recording errors in addition to the underlying price fluctuations. These errors affect the tape records, while execution cost is generated by the underlying prices. Averaging nearby records reduces the recording errors. Under the sampling and averaging conditions in Appendix~\ref{proof:finite-tape}, the information converges to the continuous tape limit, so sufficiently fine recordings preserve the optimized information advantage.

We next consider changes in price volatility and the dependence between observations. For a fixed calibration schedule $v$, let $\Gamma_E^0(v)$ and $\Gamma_E^\Sigma(v)$ be the covariance forms under the original and alternative Gaussian noise specifications. They describe the variances and covariances of the observed cost and, when available, the recorded prices. The mean recovery response is unchanged, and both covariance specifications are known and independent of $\theta$.

For any linear statistic $\ell$ formed from the available observations, write $\Gamma_E^0(v)[\ell]$ and $\Gamma_E^\Sigma(v)[\ell]$ for its noise variances under the original and alternative specifications. Such a statistic can be a weighted sum of price records or the observed cost. We require a common relative variance bound $\rho_\Sigma$ satisfying
\[
(1-\rho_\Sigma)\Gamma_E^0(v)[\ell]
\leq
\Gamma_E^\Sigma(v)[\ell]
\leq
(1+\rho_\Sigma)\Gamma_E^0(v)[\ell].
\]
The same bound holds for every linear statistic and every admissible calibration schedule under both observation models. It controls changes in the noise affecting the weighted summaries used to learn the recovery parameter. For $\rho_\Sigma<1$, a statistic has zero variance under one specification exactly when it has zero variance under the other.

\begin{samepage}
\begin{proposition}[Covariance robustness]
\label{prop:covariance-radius}
Under the original noise specification, let $R_0$ be the ratio of optimized completed tape information to optimized cost information,
\[
R_0
=
\frac{J_{CY}^{\star,0}}{J_C^{\star,0}}
>1.
\]
Every alternative Gaussian noise specification with known covariance independent of $\theta$ and satisfying
\[
\boxed{
\rho_\Sigma
<
\frac{R_0-1}{R_0+1}
}
\]
preserves
\[
J_{CY}^{\star,\Sigma}
>
J_C^{\star,\Sigma}
\]
and, under the regularity conditions of Theorem~\ref{thm:minimax-orders}, the strict ordering of the first order minimax calibration episode constants.
\end{proposition}
\end{samepage}

The proof is in Appendix~\ref{proof:covariance-radius}. The completed tape therefore retains its calibration advantage across a range of price volatility and correlation patterns. A larger initial information advantage permits a wider range of covariance changes under this guarantee.

\section{Conclusion}
\label{sec:conclusion}

Completed price tapes improve AMM execution schedule selection by retaining information that the cost summary cannot capture. Optimizing calibration separately under cost and tape observations yields the strict inequality $J_{CY}^\star>J_C^\star$. For regular recovery models, the fixed calibration budget and the worst case expected count under adaptive stopping have the common first order ratio $J_C^\star/J_{CY}^\star<1$ at the same execution accuracy. Longer recovery windows increase optimized tape information, and sufficiently fine observations preserve its decision value.

\bibliographystyle{unsrtnat}
\bibliography{references}

\clearpage
\appendix

\section{Execution Model and Decision Regret}
\label{app:bounded-energy}

\subsection{Proof of Proposition~\ref{prop:bounded-energy}}
\label{proof:optimal-execution}
\pushQED{\qed}

We use the recovery measure $\zeta$ from Section~\ref{sec:bounded-decisions} to describe the local AMM price response within a fixed liquidity regime. Its weights specify how strongly each recovery rate $\beta$ contributes to price impact and incorporate the local quote sensitivity. A trade of size $v(s)\,ds$ at time $s$ leaves a price displacement $G_\zeta(t-s)v(s)\,ds$ at time $t\geq s$. Let $p^{\mathrm{pool}}(t)$ and $p^{\mathrm{ref}}(t)$ denote the pool marginal log price and the external reference log price. Aggregating the contributions of previous trades gives

\[
\begin{aligned}
p^{\mathrm{pool}}(t)-p^{\mathrm{ref}}(t)
&=
\int_0^{t\wedge T}\int_{I_\beta}
e^{-\beta(t-s)}\,\zeta(d\beta)\,v(s)\,ds\\
&=
\int_0^{t\wedge T}G_\zeta(t-s)v(s)\,ds.
\end{aligned}
\]

Weighting this displacement by the execution rate gives execution cost in the local model of Section~\ref{sec:bounded-decisions}. Symmetrizing the integral over ordered trade times yields

\[
\begin{aligned}
\int_0^T v(t)\bigl[p^{\mathrm{pool}}(t)-p^{\mathrm{ref}}(t)\bigr]\,dt
&=
\frac12\int_0^T\int_0^T
G_\zeta(|t-s|)v(t)v(s)\,ds\,dt\\
&=C_\zeta(v).
\end{aligned}
\]

Proportional fees and common permanent components contribute the same quantity term to every admissible schedule.

We first prove strict convexity by expressing the quadratic form as an integral of squares. The argument also covers finite signed measures, which are needed for schedule derivatives below.

For a recovery rate $\beta>0$ and a finite signed measure $\mu$ on $[0,T]$, define its exponential response by

\[
z_{\beta,\mu}(x)
=
\int_{[0,x\wedge T]}
e^{-\beta(x-s)}\,\mu(ds),
\qquad x\geq0.
\]

The elementary identity

\[
2\beta\int_{s\vee t}^\infty
e^{-\beta(x-s)}e^{-\beta(x-t)}\,dx
=
e^{-\beta|t-s|}
\]

and Fubini's theorem give

\[
\iint_{[0,T]^2}
e^{-\beta|t-s|}\,\mu(dt)\mu(ds)
=
2\beta\int_0^\infty z_{\beta,\mu}(x)^2\,dx.
\]

The interchange is justified by the finite total variation of $\mu$. If the right hand side is zero, then $z_{\beta,\mu}=0$ almost everywhere. The function

\[
e^{\beta x}z_{\beta,\mu}(x)
=
\int_{[0,x\wedge T]}e^{\beta s}\,\mu(ds)
\]

is right continuous, so it vanishes everywhere. It determines the weighted measure $e^{\beta s}\mu(ds)$, which must therefore be zero. Hence $\mu=0$. Integrating against a nonzero positive recovery law $\zeta$ proves strict positivity for every nonzero signed measure and strict convexity of $C_\zeta$.

To prove existence, take a sequence of admissible schedules $v_n$ whose costs approach the infimum. Let

\[
P_n(t)=\int_0^t v_n(s)\,ds
\]

be the cumulative quantity executed by time $t$. These functions are nondecreasing and share the Lipschitz bound $RQ/T$, with $P_n(0)=0$ and $P_n(T)=Q$. A diagonal subsequence converges on a countable dense subset of $[0,T]$, and the common Lipschitz bound makes the convergence uniform. Its limit $P$ has the same properties. Since $P$ is absolutely continuous, its derivative $v=P'$ is an admissible schedule.

Write $z_{\beta,v}$ for the response associated with the measure $v(t)\,dt$. Integration by parts gives

\[
z_{\beta,v}(t)
=
P(t)-\beta\int_0^t e^{-\beta(t-s)}P(s)\,ds,
\qquad 0\leq t\leq T.
\]

Thus uniform convergence of the cumulative quantities gives uniform convergence of the responses on $I_\beta\times[0,T]$. After execution, $z_{\beta,v}(x)=e^{-\beta(x-T)}z_{\beta,v}(T)$. The square integral identity therefore yields

\[
C_\zeta(v)
=
\int_{I_\beta}
\left[
\beta\int_0^T z_{\beta,v}(t)^2\,dt
+
\frac12z_{\beta,v}(T)^2
\right]\zeta(d\beta).
\]

The recovery rate interval is compact and $\zeta$ is finite, so $C_\zeta(v_n)\to C_\zeta(v)$. The limit schedule attains the infimum, and strict convexity makes it unique. This proves Proposition~\ref{prop:bounded-energy}.
\popQED

Symmetry is an additional structural conclusion. Let
$\mathcal Rv(t)=v(T-t)$. Since
\[
C_\zeta(\mathcal Rv)=C_\zeta(v)
\]
and $\mathcal R$ preserves $\Vset$, uniqueness gives
\[
v_\zeta^\star(t)=v_\zeta^\star(T-t)
\quad\text{for a.e. }t.
\]

For a kernel $G$ and a finite signed measure $\mu$ on $[0,T]$, define the integral operator by
\[
(\mathcal K_G\mu)(t)=\int_{[0,T]}G(|t-s|)\,\mu(ds).
\]
For an execution rate $v$, we write $\mathcal K_Gv$ for the action of this operator on the execution measure $v(s)\,ds$.

Let

\[
\Psi_\zeta(t)
=
(\mathcal K_{G_\zeta}v_\zeta^\star)(t)
\]

denote the marginal execution cost at time $t$. The first variation at the optimizer gives

\[
\int_0^T
\Psi_\zeta(t)\{v(t)-v_\zeta^\star(t)\}\,dt
\geq0
\qquad
\text{for every }v\in\Vset.
\]

Consider transferring a small quantity from times with positive execution to times with unused capacity. Such a transfer cannot reduce cost. Consequently, the marginal costs where volume can be removed are no greater than those where volume can be added, apart from sets of measure zero. Choosing a threshold $\lambda_\zeta$ between these marginal costs yields the Karush--Kuhn--Tucker (KKT) conditions for the quantity and trading rate constraints, valid for almost every $t$:

\[
\Psi_\zeta(t)
\begin{cases}
\geq\lambda_\zeta,
&v_\zeta^\star(t)=0,\\
=\lambda_\zeta,
&0<v_\zeta^\star(t)<RQ/T,\\
\leq\lambda_\zeta,
&v_\zeta^\star(t)=RQ/T.
\end{cases}
\]

\subsection{Optimizer regularity and a regular family}
\label{proof:regular-family}

\paragraph{Optimizer regularity conditions.}
\label{app:optimizer-regularity}
The following conditions are formal requirements of
Definition~\ref{def:regular-chart}. On an open interval containing $K$,
the optimizer has a fixed finite number of zero, free, and capped regions.
Each switching position is $C^1$ in $\theta$. After mapping each free
interval to a fixed reference interval, its execution rate is a $C^1$
function of $\theta$ with values in the space $C^1$. The potential and
quantity equations have an invertible linearization with respect to the
switching positions, the free interval execution rates, and the multiplier.
At each moving interface, the KKT potential has zero first spatial
derivative and a nonzero one sided second derivative. These requirements
apply to any fixed finite partition into zero, free, and capped regions.

We construct a positive recovery family in which a small change in the recovery parameter produces a smooth, nonzero change in the optimal trading schedule. We begin with a single exponential kernel, whose optimizer has two capped endpoint intervals and a free central interval. We then show that this pattern persists under small kernel changes, while the switching times and the execution rate vary smoothly. This allows us to replace the single recovery rate by a strictly positive recovery density. Finally, we choose a parameter direction that changes the relative marginal execution costs at two times in the free interval, forcing the optimal schedule to change.

Write $\bar v=RQ/T$, fix $\beta_0\in\operatorname{int}(I_\beta)$, and let
$G_0(u)=e^{-\beta_0u}$.
The unique solution $a_0\in(0,T/2)$ of
\begin{equation}
\left(1-\frac{2a_0}{T}\right)e^{-\beta_0a_0}=1-\frac1R,
\qquad
c_0=\bar v(1-e^{-\beta_0a_0})
\label{eq:capped-exponential-base}
\end{equation}
defines the feasible schedule $v_0$ that equals $\bar v$ on
$[0,a_0]\cup[T-a_0,T]$ and $c_0$ between them. Put
$\lambda_0=2c_0/\beta_0$. Direct integration gives
\[
\mathcal K_{G_0}v_0=\lambda_0\quad\text{on }[a_0,T-a_0],
\]
and, for $0\leq t\leq a_0$,
\[
(\mathcal K_{G_0}v_0)(t)-\lambda_0
=\frac{2(\bar v-c_0)}{\beta_0}
  \{1-\cosh(\beta_0(a_0-t))\}.
\]
Since $\bar v>c_0$ and $\cosh x\geq1$, the marginal execution cost satisfies $(\mathcal K_{G_0}v_0)(t)\leq\lambda_0$ on the left capped interval. Symmetry gives the same inequality on the right capped interval, while the preceding identity gives equality throughout the free interval. These are the KKT conditions from Appendix~\ref{proof:optimal-execution}, so the feasible schedule $v_0$ is the unique optimizer. Writing $\Psi_0=\mathcal K_{G_0}v_0$, differentiation gives the contact identities
\[
\Psi_0(a_0)=\lambda_0,
\qquad \Psi_0'(a_0)=0,
\qquad \Psi_0''(a_0^-)=2\beta_0(c_0-\bar v)<0.
\]

\begin{lemma}
\label{lem:free-boundary-chart}
There is an open $C^4([0,T])$ neighborhood of $G_0$ on which the free
potential and mass equations have a $C^1$ solution consisting of a switching
point, a symmetric $C^1$ execution rate on the free interval, and a multiplier. For every strictly
positive definite kernel in this neighborhood, the resulting schedule is the
unique optimizer in $\Vset$. The difference between its schedule measure and
$v_0(t)\,dt$ depends $C^1$ on the kernel in the completion of zero mass
finite signed measures under the norm induced by any fixed strictly positive
recovery density. If the derivative in a direction $H$ is zero, then
$\mathcal K_Hv^\star$ is constant on the free interval.
\end{lemma}

\begin{proof}
Set $b_0=T-a_0$, $I_0=[a_0,b_0]$, and $L_0=b_0-a_0$. For $a$ near $a_0$,
put
\[
\ell_a=\frac{T-2a}{L_0},
\qquad \Phi_a(x)=a+\ell_a(x-a_0).
\]
A symmetric $m\in C^1(I_0)$ defines $v_{a,m}$ by setting it equal to the cap
outside $[a,T-a]$ and to $m\circ\Phi_a^{-1}$ inside.

The unknowns are the switching position $a$, the execution rate $m$ on the fixed reference interval, and the common marginal execution cost $\lambda$. Symmetry determines the other switching position as $T-a$. We solve two conditions: marginal execution cost must be constant throughout the free interval, and total executed quantity must equal $Q$. Expressing the free interval in fixed coordinates allows us to compare these equations as the kernel and switching position change.

For $k=1,3$, let $C^k_{\mathrm{sym}}(I_0)$ denote the $C^k$ functions satisfying $f(x)=f(T-x)$ on $I_0$. The subscript $\mathrm{sym}$ indicates symmetry about $T/2$. We use $X$ for the unknown triples $(a,m,\lambda)$ and $Y$ for the potential and quantity residuals:
\[
X=\mathbb R\times C^1_{\mathrm{sym}}(I_0)\times\mathbb R,
\qquad
Y=C^3_{\mathrm{sym}}(I_0)\times\mathbb R.
\]
With the usual $C^k$ norms, these are Banach spaces.

Here $C^4$ regularity concerns the lag variable $u\in[0,T]$. The symmetry
of the two-variable kernel follows from its argument $|t-s|$.

The first residual measures departure from a constant marginal execution cost on the free interval. The second is total executed quantity minus $Q$. These residuals define
\[
\mathcal F(G,a,m,\lambda)
=
\left(
(\mathcal K_Gv_{a,m})\circ\Phi_a-\lambda,\,
2a\bar v+\ell_a\int_{I_0}m-Q
\right).
\]
We seek $\mathcal F(G,a,m,\lambda)=(0,0)$.

The regularity of this map can be checked in fixed coordinates. With
$\mathscr G(z)=\int_0^zG(u)\,du$, its potential component before subtracting
$\lambda$ is
\begin{align*}
\mathscr P(G,a,m)(x)
={}&\bar v\{\mathscr G(\Phi_a(x))
             -\mathscr G(\ell_a(x-a_0))\}\\
 &+\bar v\{\mathscr G(T-\Phi_a(x))
             -\mathscr G(\ell_a(b_0-x))\}
   +\mathscr P_{\mathrm{free}}(G,a,m)(x),\\
\mathscr P_{\mathrm{free}}(G,a,m)(x)
={}&\ell_a\int_{I_0}G(\ell_a|x-y|)m(y)\,dy.
\end{align*}
The free contribution satisfies
\begin{align*}
\mathscr P_{\mathrm{free}}''(x)
&=\ell_a^3\int_{I_0}G''(\ell_a|x-y|)m(y)\,dy
  +2\ell_a^2G'(0)m(x),\\
\mathscr P_{\mathrm{free}}'''(x)
&=\ell_a^4\int_{I_0}\operatorname{sgn}(x-y)
                       G'''(\ell_a|x-y|)m(y)\,dy
  +2\ell_a^2G'(0)m'(x).
\end{align*}
Differentiation with respect to $a$ in the last integral uses the continuous
function $G''''$. All remaining terms are compositions on compact intervals
or bounded linear maps in $m$. These formulas and uniform continuity of $G''''$ prove that $\mathcal F$ is $C^1$ from a neighborhood of $(G_0,a_0,c_0,\lambda_0)$ in $C^4([0,T])\times X$ into $Y$.

At $(G_0,a_0,c_0,\lambda_0)$, the variation of the schedule measure is
\[
\delta q=(\bar v-c_0)\dot a(\delta_{a_0}+\delta_{b_0})
          +\dot m(t)\,dt\big|_{I_0}.
\]
The moving evaluation term is zero because $\Psi_0$ is constant on $I_0$.
We solve the linearized potential equation explicitly. For a scalar $A$ and a symmetric density $w$ on $I_0$, define

\[
W(t)=
A\{e^{-\beta_0(t-a_0)}+e^{-\beta_0(b_0-t)}\}
+\int_{a_0}^{b_0}e^{-\beta_0|t-s|}w(s)\,ds.
\]

This is the potential generated by endpoint quantities $A$ and an interior trading density $w$. Splitting the integral at $t$ and differentiating gives

\[
\begin{aligned}
W''(t)&=\beta_0^2W(t)-2\beta_0w(t),\\
W'(a_0^+)&=\beta_0W(a_0)-2\beta_0A,\\
W'(b_0^-)&=-\beta_0W(b_0)+2\beta_0A.
\end{aligned}
\]

For a prescribed symmetric potential $f\in C^3(I_0)$, let $m_f$ denote the signed interior density and $A_f$ the signed quantity at each endpoint whose combined potential is $f$. Solving the preceding differential and boundary identities gives

\[
m_f(t)=\frac{\beta_0^2f(t)-f''(t)}{2\beta_0},
\qquad
A_f=\frac{f(a_0)-f'(a_0)/\beta_0}{2}.
\]

Positive and negative values represent additions and removals of trading quantity in this linear calculation.

These choices also suffice. The difference $W-f$ solves $y''=\beta_0^2y$, with $y'(a_0)=\beta_0y(a_0)$ and $y'(b_0)=-\beta_0y(b_0)$. Substituting the two exponential solutions shows that both coefficients vanish. Thus

\[
\omega_f=A_f(\delta_{a_0}+\delta_{b_0})
      +m_f(t)\,dt\big|_{I_0}
\]

is the unique measure of this form with potential $f$.

Its total quantity is

\[
\mathscr L(f)
=2A_f+\int_{I_0}m_f(t)\,dt
=f(a_0)+\frac{\beta_0}{2}\int_{I_0}f(t)\,dt,
\]

where the last equality uses symmetry. In particular, $\mathscr L(1)=1+\beta_0L_0/2$. The linearized equations are

\[
\mathcal K_{G_0}\delta q-\dot\lambda=f,
\qquad
\delta q([0,T])=r
\]

The potential equation has target $f+\dot\lambda$. Adding this constant shifts the interior density by $\beta_0\dot\lambda/2$ and each endpoint quantity by $\dot\lambda/2$. The quantity constraint then determines $\dot\lambda$, giving the unique solution

\begin{equation}
\begin{aligned}
\dot\lambda
&=\frac{r-\mathscr L(f)}{1+\beta_0L_0/2},\\
\dot a
&=\frac{A_f+\dot\lambda/2}{\bar v-c_0},\\
\dot m
&=m_f+\frac{\beta_0\dot\lambda}{2}.
\end{aligned}
\label{eq:free-boundary-inverse}
\end{equation}

If the two interfaces are varied independently, the same calculation uses

\[
A_L=\frac{f(a_0)-f'(a_0)/\beta_0}{2},
\qquad
A_R=\frac{f(b_0)+f'(b_0)/\beta_0}{2},
\]

with total quantity

\[
\frac{f(a_0)+f(b_0)}2+
\frac{\beta_0}{2}\int_{I_0}f(t)\,dt.
\]

The multiplier has the same positive denominator.

Both denominators are positive. These formulas bound $|\dot a|+\|\dot m\|_{C^1}+|\dot\lambda|$ by a constant times $\|f\|_{C^3}+|r|$. Together with the differentiability of $\mathcal F$, this verifies the hypotheses of the Banach implicit function theorem. The switching position, free execution rate, and multiplier consequently depend $C^1$ on the kernel. After reducing the kernel neighborhood, continuity of the derivative ensures that the linearization remains invertible.

The execution rate on the free interval stays between zero and $\bar v$.
The potential $\Psi=\mathcal K_Gv$ is constant
on that interval and has continuous first derivative across each
interface. On the cap side of the left interface,
\[
\Psi''(a^-)=2G'(0)\{\bar v-m(a_0)\}<0,
\]
because $\Psi''(a^+)=0$, $G'(0)<0$, and the free execution rate is below the cap.
This follows also from
$\Psi''=\mathcal K_{G''}v+2G'(0)v$ on each region.
Continuity preserves the strict cap inequality away from the interfaces, and
the displayed contact and Taylor's theorem establish it near them. Thus the
schedule satisfies the KKT conditions. Strict positive definiteness gives
global optimality and uniqueness.

We now identify the derivative of the resulting schedule measure. Let
$(a_\theta,m_\theta)$ be a $C^1$ curve in these coordinates and put
$\widetilde m_\theta=m_\theta\circ\Phi_{a_\theta}^{-1}$ on its free interval.
At $t=\Phi_{a_\theta}(x)$ its derivative is
\[
\partial_\theta\widetilde m_\theta(t)
=\dot m_\theta(x)
 -m_\theta'(x)\frac{\partial_\theta\Phi_{a_\theta}(x)}{\ell_{a_\theta}}.
\]
The schedule derivative is the finite signed measure
\begin{align*}
\dot\mu_\theta
={}&\partial_\theta\widetilde m_\theta(t)
        \1_{(a_\theta,T-a_\theta)}(t)\,dt\\
 &+\{\bar v-m_\theta(a_0)\}\dot a_\theta
        (\delta_{a_\theta}+\delta_{T-a_\theta}).
\end{align*}
The quantity equation gives $\dot\mu_\theta([0,T])=0$. We verify convergence in the induced norm directly. Fix a strictly positive recovery density $g$. For this calculation, use the same quadratic form to define $\|\omega\|_g$ on all finite signed measures. Since the recovery rates are bounded,

\[
\begin{aligned}
\|\delta_x-\delta_y\|_g^2
&=2\int_{I_\beta}
g(\beta)\{1-e^{-\beta|x-y|}\}\,d\beta\\
&\leq
2|x-y|\int_{I_\beta}\beta g(\beta)\,d\beta.
\end{aligned}
\]

Thus $\|\delta_x-\delta_y\|_g\leq C_g|x-y|^{1/2}$. A boundary displacement $d$ consequently satisfies

\[
\left\|
\int_a^{a+d}\delta_s\,ds-d\delta_a
\right\|_g
\leq
\int_0^{|d|}C_g\sqrt{u}\,du
=\frac23C_g|d|^{3/2},
\]

where the integral is oriented when $d<0$. Replacing the changing interval by its first order point mass therefore leaves an error smaller than $|d|$.

For a density change $r$, we also have

\[
\|r(t)\,dt\|_g
\leq \sqrt{G_g(0)}\|r\|_{L^1}.
\]

Consider simultaneous increments $d$ in $a$ and $n$ in $m$, and put $\varepsilon=|d|+\|n\|_{C^1}$. On the common free interval, Taylor expansion and uniform continuity of $m'$ give a density remainder $o(|d|)$. The simultaneous change in $m$ contributes a term of order $|d|\|n\|_{C^1}$. The two moving boundary intervals contribute $O(|d|^{3/2})+O(\varepsilon^2)$ in the induced norm. Together these estimates give a remainder $o(\varepsilon)$, proving differentiability with respect to all coordinates.

The derivative is continuous: its interior density varies continuously in $L^1$, uniformly over bounded coordinate directions, while its endpoint coefficients are continuous and the point masses satisfy the estimate above. Along solutions of the quantity equation, schedule differences and their derivatives have zero total mass. This proves the asserted $C^1$ dependence in the zero mass completion.
Finally, differentiating the constant free potential gives
$\mathcal K_Hv^\star+\mathcal K_G\dot\mu=\dot\lambda$ there. A zero
schedule derivative therefore makes $\mathcal K_Hv^\star$ constant.
\end{proof}

\begin{lemma}
\label{lem:positive-scalar-family}
For every $T,Q>0$, $R>1$, and positive compact decay interval $I_\beta$,
there are smooth functions $g,h$ and a parameter radius $\theta_{\mathrm{radius}}>0$ such that
$g_\theta=g+\theta h$ is a regular one parameter recovery model on
$[-2\theta_{\mathrm{radius}},2\theta_{\mathrm{radius}}]$, with unit mass and a nonzero optimizer derivative
throughout. In particular, $K=[-\theta_{\mathrm{radius}},\theta_{\mathrm{radius}}]$ lies inside a larger chart.
\end{lemma}

\begin{proof}
Use the exponential base above and define
$P_t(\beta)=\int_0^Te^{-\beta|t-s|}v_0(s)\,ds$. For $a_0<t<T/2$,
direct integration gives
\begin{equation}
P_t(\beta)-P_{T/2}(\beta)
=\frac{\bar v}{\beta}\{e^{(\beta-\beta_0)a_0}-1\}
 \{e^{-\beta t}+e^{-\beta(T-t)}-2e^{-\beta T/2}\}.
\label{eq:transverse-potential-formula}
\end{equation}
Fix one such $t_*$, put $L_\beta=|I_\beta|$, and set
\[
\phi=P_{t_*}-P_{T/2},
\qquad h=\phi-L_\beta^{-1}\int_{I_\beta}\phi(\beta)\,d\beta.
\]
The formula shows that $\phi(\beta_0)=0$ and $\phi$ changes sign at
$\beta_0$, so $h\neq0$. Moreover,
\[
\int_{I_\beta}h=0,
\qquad \int_{I_\beta}\phi h=\|h\|_{L^2(I_\beta)}^2>0.
\]
Thus the kernel direction $H_h(u)=\int e^{-\beta u}h(\beta)\,d\beta$
has a nonconstant potential $\mathcal K_{H_h}v_0$ on the free interval.

Choose a nonnegative $C^\infty$ function $\psi$ supported in $(-1,1)$ with
integral one. For $0<p<1$ and
$0<\eta<\operatorname{dist}(\beta_0,\partial I_\beta)$, put
\begin{equation}
g_{\eta,p}(\beta)
=(1-p)\eta^{-1}\psi((\beta-\beta_0)/\eta)+\frac p{L_\beta}.
\label{eq:positive-recovery-density}
\end{equation}
Its mass is one and its minimum is at least $p/L_\beta$. Uniform bounds on
the first four lag derivatives of $e^{-\beta u}$ and their $\beta$
derivatives give
\[
\|G_{g_{\eta,p}}-G_0\|_{C^4([0,T])}\leq C(\eta+p).
\]
Choose $\eta,p$ small enough to enter the neighborhood of
Lemma~\ref{lem:free-boundary-chart}. Coordinate continuity keeps $t_*$ in
the free interval and preserves the positive difference between the
$H_h$ potentials at $t_*$ and $T/2$. Set $g=g_{\eta,p}$ and then choose
$\theta_{\mathrm{radius}}>0$ small enough that $G_{g+\theta h}$ stays in that neighborhood,
the same potential difference remains positive for $|\theta|\leq2\theta_{\mathrm{radius}}$,
and
\[
\theta_{\mathrm{radius}}\leq\frac{p}{4L_\beta\|h\|_\infty}.
\]
Consequently $g_\theta\geq p/(2L_\beta)$ and its mass stays one. Each
kernel is strictly positive definite. The chart lemma gives the regular
optimizer and its derivative in the induced norm. The positive potential difference
makes this derivative nonzero throughout the larger interval. The contact
identities in that lemma supply the required interface geometry.
\end{proof}

\subsection{Proof of Proposition~\ref{prop:decision-curvature}}
\label{proof:decision-curvature}

The cost change has a linear term and a quadratic term. We show that the moving interfaces contribute only $O(|t|^3)$ to the linear term, while the schedule derivative determines the leading quadratic term. Fix a reference parameter $\theta_0$ and work on a compact interval inside the regular model. Bounds are taken on a slightly larger compact interval so that they also apply to $\theta+t$ for small $t$.

Uniform positivity of the recovery densities gives constants $0<c_K\leq C_K<\infty$ such that

\[
c_Kg_{\theta_0}(\beta)
\leq g_\theta(\beta)
\leq C_Kg_{\theta_0}(\beta).
\]

Each exponential kernel defines a nonnegative quadratic form. Integrating with these density bounds gives

\[
c_K\|\omega\|_{\theta_0}^2
\leq \mathcal B_\theta(\omega,\omega)
\leq C_K\|\omega\|_{\theta_0}^2.
\]

The inequalities extend from finite signed measures of zero total mass to their completion. They allow us to measure all schedule changes in the fixed norm $\|\cdot\|_{\theta_0}$.

Let $\Delta_t=\mu_{\theta+t}^\star-\mu_\theta^\star$ be the change in the optimal schedule measure. Definition~\ref{def:regular-chart} gives

\[
\Delta_t=t\dot\mu_\theta+o(t).
\]

The remainder divided by $|t|$ tends to zero in the norm $\|\cdot\|_{\theta_0}$, uniformly in $\theta$ on the compact parameter interval. This follows from continuity of the derivative.

Let $\Psi_\theta=\mathcal K_{G_{g_\theta}}v_\theta^\star$ denote marginal execution cost, and let $\lambda_\theta$ be its KKT multiplier. Evaluating both schedules under the true parameter $\theta$, the definition of execution cost and expansion of the symmetric bilinear form give

\[
\begin{aligned}
&C_{g_\theta}(v_{\theta+t}^\star)-C_{g_\theta}(v_\theta^\star)\\
&\quad=
\mathcal B_\theta(\mu_\theta^\star,\Delta_t)
+\frac12\mathcal B_\theta(\Delta_t,\Delta_t)\\
&\quad=
\int_{[0,T]}(\Psi_\theta-\lambda_\theta)\,d\Delta_t
+\frac12\mathcal B_\theta(\Delta_t,\Delta_t).
\end{aligned}
\]

In the second equality, the cross term is the integral of marginal execution cost against the schedule change. Both schedules execute quantity $Q$, so $\Delta_t([0,T])=0$. Subtracting $\lambda_\theta$ therefore leaves the integral unchanged.

We first bound the integral. Where both schedules are free, $\Psi_\theta-\lambda_\theta=0$. Where both are zero or both equal the cap, their difference is zero. The integral is therefore supported on the short intervals swept out by the moving interfaces.

Write $a_j(\theta)$ for these interfaces and $\bar v=RQ/T$ for the rate cap. Continuity and the KKT conditions give $\Psi_\theta(a_j(\theta))=\lambda_\theta$, and the contact condition gives $\Psi_\theta'(a_j(\theta))=0$. The second derivative of the potential satisfies

\[
\|\Psi_\theta''\|_\infty
\leq
Q\|G_{g_\theta}''\|_\infty
+2\bar v\,|G_{g_\theta}'(0)|,
\]

with derivatives understood almost everywhere. This bound is uniform on the compact parameter interval. Taylor's formula consequently gives

\[
|\Psi_\theta(s)-\lambda_\theta|
\leq B|s-a_j(\theta)|^2
\]

near each interface, for a uniform constant $B$.

The finitely many interfaces have bounded derivatives on the compact parameter interval, so each moves by $O(|t|)$, uniformly in $\theta$. Each swept interval therefore has length $O(|t|)$, and the potential gap on it is $O(t^2)$. Since the execution rate difference is bounded by $\bar v$, integration gives

\[
\left|
\int_{[0,T]}(\Psi_\theta-\lambda_\theta)\,d\Delta_t
\right|
\leq
\frac{B\bar v}{3}
\sum_j
|a_j(\theta+t)-a_j(\theta)|^3
=O(|t|^3).
\]

For the quadratic term, Cauchy--Schwarz, the uniform norm comparison, and boundedness of $\dot\mu_\theta$ on the compact parameter interval give

\[
\mathcal B_\theta(\Delta_t,\Delta_t)
=
t^2\mathcal B_\theta(\dot\mu_\theta,\dot\mu_\theta)
+o(t^2),
\]

uniformly in $\theta$.

Combining the two estimates and dividing by $M_0Q^2$ yields

\[
\mathcal L_\theta(v_{\theta+t}^\star)
=
\frac{t^2}{2M_0Q^2}
\mathcal B_\theta(\dot\mu_\theta,\dot\mu_\theta)
+o(t^2).
\]

Finally, $\dot\mu_\theta\neq0$ and the lower norm bound imply $\mathcal B_\theta(\dot\mu_\theta,\dot\mu_\theta)>0$. This proves Proposition~\ref{prop:decision-curvature}, including its uniform remainder.\qed

\section{Information Gain}
\label{app:gaussian-information}

\subsection{Proof of Proposition~\ref{prop:physical-information}}
\label{proof:physical-information}

We first verify that the recovery response belongs to the Cameron--Martin space. The mean sensitivity is
\[
r_v(t)
=
\frac1Q
\int_{I_\beta}
h(\beta)
\int_0^{t\wedge T}
e^{-\beta(t-s)}v(s)\,ds\,d\beta,
\qquad 0\leq t\leq T+U.
\]
It is absolutely continuous and satisfies $r_v(0)=0$. Extending $v$ by zero after $T$, differentiation and the condition $\int_{I_\beta}h(\beta)\,d\beta=0$ give, almost everywhere,
\[
\dot r_v(t)
=
-\frac1Q
\int_{I_\beta}
\beta h(\beta)
\int_0^{t\wedge T}
e^{-\beta(t-s)}v(s)\,ds\,d\beta.
\]
Since $v\geq0$ and $\int_0^T v=Q$,
\[
|\dot r_v(t)|
\leq
\int_{I_\beta}\beta|h(\beta)|\,d\beta
<\infty.
\]
Together with the positive lower bound on $\sigma$, this proves $r_v\in\Hcm$.

Let $F_v(s)=\int_s^T v(t)\,dt$ denote the quantity remaining to be executed at time $s$. Stochastic Fubini and Itô isometry give
\[
L_vX=\frac1Q\int_0^T F_v(s)\sigma(s)\,dW(s),
\qquad
V_v=\frac1{Q^2}\int_0^T\sigma(s)^2F_v(s)^2\,ds.
\]
The rate cap implies $F_v(s)\geq Q/2$ for $0\leq s\leq T/(2R)$, and hence
\[
V_v\geq\frac{\underline\sigma^2T}{8R}>0.
\]
The function representing the cost functional is
\[
k_{L,v}(t)
=
\frac1Q\int_0^{t\wedge T}\sigma(s)^2F_v(s)\,ds.
\]
Its derivative is $\sigma(s)^2F_v(s)/Q$ during execution and zero during recovery. It belongs to $\Hcm$, with
\[
\|k_{L,v}\|_{\Hcm}^2=V_v.
\]
For every $f\in\Hcm$, the condition $f(0)=0$ and Fubini's theorem give
\[
\begin{aligned}
\langle f,k_{L,v}\rangle_{\Hcm}
&=\frac1Q\int_0^T F_v(s)\dot f(s)\,ds\\
&=\frac1Q\int_0^T v(t)
      \left(\int_0^t\dot f(s)\,ds\right)dt\\
&=L_vf.
\end{aligned}
\]
Cauchy--Schwarz therefore gives $|L_vf|\leq\sqrt{V_v}\|f\|_{\Hcm}$, verifying boundedness. Taking $f=r_v$ gives the cost projection used in the main text.

The cost record has the scalar Gaussian distribution
\[
C_v\sim N\bigl(L_vm_{\theta,v},\,V_v+\tau^2\bigr).
\]
Its mean derivative is $L_vr_v$, and its variance does not depend on $\theta$. The Gaussian density therefore gives
\[
J_C(v)=\frac{(L_vr_v)^2}{V_v+\tau^2}.
\]
For the tape, write $\ell_v(\theta)$ for its log likelihood. Since $r_v\in\Hcm$, the Gaussian shift likelihood formula gives the score
\[
\begin{aligned}
\partial_\theta\ell_v(\theta)
&=
\int_0^{T+U}
\frac{\dot r_v(t)}{\sigma(t)^2}
\{dY_v(t)-\dot m_{\theta,v}(t)\,dt\}\\
&=
\int_0^{T+U}
\frac{\dot r_v(t)}{\sigma(t)}\,dW(t).
\end{aligned}
\]
The score has mean zero. By Itô isometry, its variance, and thus the Fisher information in the tape, is
\[
\mathbb E_\theta
\bigl[(\partial_\theta\ell_v(\theta))^2\bigr]
=
\int_0^{T+U}
\frac{\dot r_v(t)^2}{\sigma(t)^2}\,dt
=
\|r_v\|_{\Hcm}^2.
\]
Observing $(C_v,Y_v)$ also determines the residual $C_v-L_vY_v=\tau Z$. This residual is independent of the tape and has a distribution that does not depend on $\theta$. When $\tau=0$, it is identically zero. Consequently, the cost record adds no score to that of the observed tape, and
\[
J_{CY}(v)=\|r_v\|_{\Hcm}^2.
\]
Subtracting the cost information and adding and subtracting $(L_vr_v)^2/V_v$ gives the decomposition in Proposition~\ref{prop:physical-information}.\qed

\subsection{Proof of Theorem~\ref{thm:strict-information}}
\label{proof:strict-information}

We first show that both information functions attain finite maxima. For any sequence of admissible calibration schedules $v_n$, define the cumulative executed quantities
\[
P_n(t)=\int_0^t v_n(s)\,ds.
\]
These functions are nondecreasing, have common Lipschitz bound $RQ/T$, and satisfy $P_n(0)=0$ and $P_n(T)=Q$. The subsequence argument in Appendix~\ref{proof:optimal-execution} gives uniform convergence along a subsequence to a cumulative quantity $P$, whose derivative $v=P'$ is admissible.

Define the kernel response to the recovery direction by
\[
H_h(t)=\int_{I_\beta}e^{-\beta t}h(\beta)\,d\beta.
\]
The condition $\int_{I_\beta}h=0$ gives $H_h(0)=0$. For $P_v(t)=\int_0^t v(s)\,ds$, differentiation and integration by parts yield
\[
\dot r_v(t)
=
\frac1Q\left[
H_h'(t-(t\wedge T))P_v(t\wedge T)
+
\int_0^{t\wedge T}H_h''(t-s)P_v(s)\,ds
\right].
\]
The derivatives of $H_h$ are bounded on $[0,T+U]$. Uniform convergence of $P_n$ therefore gives uniform convergence of $\dot r_{v_n}$ to $\dot r_v$. The remaining quantities $F_{v_n}=Q-P_n$ also converge uniformly.

The identities in Appendix~\ref{proof:physical-information} now give convergence of $L_{v_n}r_{v_n}$, $V_{v_n}$, and $J_{CY}(v_n)$. The uniform positive lower bound on $V_v$ gives convergence of $J_C(v_n)$ as well. Both information functions are uniformly bounded by the estimates in that appendix. Applying this argument to a maximizing sequence proves attainment of each finite maximum.

We next prove that the optimal cost information is positive. Suppose $L_vr_v=0$ for every admissible $v$. Since $R>1$, every bounded function $w$ satisfying $\int_0^T w=0$ gives an admissible perturbation $v_\varepsilon=Q/T+\varepsilon w$ for all sufficiently small $|\varepsilon|$. The identity
\[
L_vr_v
=
\frac1{2Q^2}
\int_0^T\int_0^T
H_h(|t-s|)v(t)v(s)\,dt\,ds
\]
shows that the coefficient of $\varepsilon^2$ must vanish. Hence
\[
\int_0^T\int_0^T
H_h(|t-s|)w(t)w(s)\,dt\,ds=0.
\]
Take $w$ to be the difference of two interval indicators, each divided by its interval length, with the intervals shrinking towards $x,y\in[0,T]$. Continuity of $H_h$ gives
\[
2H_h(0)-2H_h(|x-y|)=0.
\]
Thus $H_h$ vanishes on $[0,T]$. Analyticity and uniqueness of the Laplace transform imply $h=0$, contradicting the nonzero recovery direction. Therefore $J_C^\star>0$.

To prove strict information gain, fix an admissible schedule $v$. Its remaining response at the end of execution, for recovery rate $\beta$, is
\[
A_v(\beta)
=
\int_0^T e^{-\beta(T-s)}v(s)\,ds
\geq Qe^{-\beta T}>0.
\]
During recovery, the time derivative of the mean sensitivity is
\[
\dot r_v(T+u)
=
-\frac1Q
\int_{I_\beta}
\beta A_v(\beta)h(\beta)e^{-\beta u}\,d\beta.
\]
Consequently,
\[
\int_T^{T+U}
\frac{\dot r_v(t)^2}{\sigma(t)^2}\,dt>0.
\]
Indeed, if this integral were zero, continuity would make the displayed Laplace transform vanish throughout the recovery interval. Analyticity and Laplace uniqueness would then give $\beta A_v(\beta)h(\beta)=0$. Since $\beta>0$ and $A_v(\beta)>0$, this contradicts $h\neq0$.

Finally, the cost representation from Appendix~\ref{proof:physical-information} and Cauchy--Schwarz give
\[
\begin{aligned}
J_C(v)
&\leq\frac{(L_vr_v)^2}{V_v}\\
&=
\frac{
\left\{Q^{-1}\int_0^T F_v(s)\dot r_v(s)\,ds\right\}^2
}{V_v}\\
&\leq
\int_0^T\frac{\dot r_v(s)^2}{\sigma(s)^2}\,ds\\
&<
\int_0^{T+U}\frac{\dot r_v(s)^2}{\sigma(s)^2}\,ds
=J_{CY}(v).
\end{aligned}
\]
Let $v_C^\star$ attain the optimal cost information. Applying the strict inequality at this schedule gives
\[
0<J_C^\star
=J_C(v_C^\star)
<J_{CY}(v_C^\star)
\leq J_{CY}^\star
<\infty.
\]
This proves Theorem~\ref{thm:strict-information}.\qed

\subsection{Proof of Corollary~\ref{cor:recovery-horizon}}
\label{proof:recovery-horizon}

Keep the same volatility function on $[0,T+U_{\max}]$. For any admissible calibration schedule $v$, extending the recovery window from $U_1$ to $U_2$, with $0<U_1<U_2\leq U_{\max}$, adds
\[
J_{CY,U_2}(v)-J_{CY,U_1}(v)
=
\int_{T+U_1}^{T+U_2}
\frac{\dot r_v(t)^2}{\sigma(t)^2}\,dt.
\]
Appendix~\ref{proof:strict-information} shows that the recovery derivative $\dot r_v$ is analytic and not identically zero. It therefore cannot vanish throughout an interval of positive length, so the displayed integral is strictly positive.

Let $v_1^\star$ be a calibration schedule attaining the optimal tape information for recovery window $U_1$, whose existence follows from Appendix~\ref{proof:strict-information}. Using this same schedule with the longer window gives
\[
J_{CY,U_1}^\star
=J_{CY,U_1}(v_1^\star)
<J_{CY,U_2}(v_1^\star)
\leq J_{CY,U_2}^\star.
\]
Theorem~\ref{thm:strict-information} also gives $0<J_C^\star<J_{CY,U_1}^\star$. Since the cost information $J_C^\star$ is independent of the recovery window, the ratio $J_C^\star/J_{CY,U}^\star$ strictly decreases as $U$ increases. This proves Corollary~\ref{cor:recovery-horizon}.\qed

\section{Minimax Episode Complexity}
\label{app:minimax-proofs}

\subsection{Proof of Theorem~\ref{thm:minimax-orders}}
\label{proof:minimax-orders}
\pushQED{\qed}

For one completed calibration episode under feedback $E$ with calibration schedule $v$, the affine mean and parameter independent covariance give the exact Gaussian log likelihood
\[
\ell_{E,v}(\theta)
=\theta S_{E,v}-\frac12\theta^2J_E(v)
+\text{a term independent of }\theta.
\]
The likelihood ratio between any two parameter values therefore depends on the data only through $S_{E,v}$, so $S_{E,v}$ is sufficient for $\theta$. Section~\ref{sec:minimax-separation} gives $S_{E,v}\sim N\{\theta J_E(v),J_E(v)\}$, which identifies the episode with a scalar Gaussian shift of information $J_E(v)$. Under a predictable sequence of calibration schedules, the cumulative information satisfies
\[
\mathcal I_{E,n}=\sum_{i=1}^nJ_E(v_i)\leq nJ_E^\star.
\]

For the uniform upper bound, repeat a control attaining $J_E^\star$, project
the resulting estimator $\widehat\theta_n$ onto a slightly larger compact
regular parameter interval to obtain $\widetilde\theta_n$, and report
$v_{\widetilde\theta_n}^\star$. Before projection,
\[
\widehat\theta_n
\sim N\left(\theta,\frac1{nJ_E^\star}\right).
\]
Proposition~\ref{prop:decision-curvature} supplies $\eta_\eps\downarrow0$
such that, uniformly for $\theta\in K$ and
$|u|\leq\sqrt{2\eps/a_K^\star}$,
\[
\mathcal L_\theta(v_{\theta+u}^\star)
\leq\frac12(a_K^\star+\eta_\eps)u^2.
\]
The Gaussian error distribution gives
\[
\Pr_\theta\!\left\{
|\widehat\theta_n-\theta|
\leq
\frac{z_{1-\delta/2}}{\sqrt{nJ_E^\star}}
\right\}
=1-\delta.
\]

To make this event imply execution regret at most $\eps$, the preceding quadratic bound shows that it suffices to require
\[
\frac{z_{1-\delta/2}}{\sqrt{nJ_E^\star}}
\leq
\sqrt{\frac{2\eps}{a_K^\star+\eta_\eps}}.
\]

Solving for $n$ and rounding upwards gives
\[
n=
\left\lceil
\frac{(a_K^\star+\eta_\eps)z_{1-\delta/2}^2}
{2J_E^\star\eps}
\right\rceil.
\]
For sufficiently small $\eps$, this event keeps the estimator inside the larger regular parameter interval. Projection therefore leaves it unchanged, and the recommended schedule has regret at most $\eps$. Rounding adds less than one episode, so $\eta_\eps\to0$ gives the required asymptotic upper bound.

A procedure with the uniform regret guarantee must also succeed with probability at least $1-\delta$ when the parameter is drawn from any prior supported in $K$. We first bound the range of nearby parameters for which one recommendation meets the regret tolerance. We then compare this range with the uncertainty remaining after $n$ calibration episodes.

Fix an interior point
$\theta_0$ of $K$ and set
\[
b_\eps=\eps^{1/4}.
\]
For sufficiently small $\eps$, the interval
$[\theta_0-b_\eps,\theta_0+b_\eps]$ lies in $K$.
For any feasible recommendation $v$, define the local success set
\[
\mathcal A_\eps(v;\theta_0)
=
\left\{
\theta:
|\theta-\theta_0|\leq b_\eps,
\quad
\mathcal L_\theta(v)\leq\eps
\right\}.
\]

\begin{lemma}
\label{lem:success-diameter}
Uniformly over feasible recommendations,
\[
\operatorname{diam}\mathcal A_\eps(v;\theta_0)
\leq
2\sqrt{\frac{2\eps}{a(\theta_0)}}\{1+o(1)\}.
\]
\end{lemma}

\begin{proof}
The variational inequality at $v_\theta^\star$ gives
\[
\mathcal L_\theta(v)
\geq
\frac{\|\mu_v-\mu_\theta^\star\|_\theta^2}{2M_0Q^2},
\]
where $\mu_v(dt)=v(t)\,dt$ and
$\|\mu\|_\theta^2=\mathcal B_\theta(\mu,\mu)$.
Uniform positivity of $g_{\theta_0}$ and boundedness of $h$ give
\[
(1-cb_\eps)\|\mu\|_{\theta_0}^2
\leq\|\mu\|_\theta^2
\leq(1+cb_\eps)\|\mu\|_{\theta_0}^2
\]
throughout the local interval, for a finite constant $c$ and all zero mass
schedule differences $\mu$. The $C^1$ map
$\theta\mapsto\mu_\theta^\star-\mu_{\theta_0}^\star$ into
$\mathcal E_{\theta_0}$ gives, uniformly for two points in that interval,
\[
\|\mu_{\theta_2}^\star-\mu_{\theta_1}^\star\|_{\theta_0}
=
Q\sqrt{M_0a(\theta_0)}
|\theta_2-\theta_1|\{1+o(1)\}.
\]
If $\theta_1$ and $\theta_2$ both belong to the success set, the triangle
inequality bounds the left hand side by
\[
2Q\sqrt{2M_0\eps}\{1+o(1)\}.
\]
Comparison proves the claim.
\end{proof}

Choose a deterministic $r_\eps\to\sqrt{2/a(\theta_0)}$ such that
the rescaled success set
\[
D_\eps(v)=\{t:\theta_0+\sqrt\eps\,t
\in\mathcal A_\eps(v;\theta_0)\}
\]
has diameter at most $2r_\eps$ for every feasible $v$. This applies to
every terminal schedule of a calibration rule.

For fixed $s>0$, let $\gamma_s=N(0,s^2)$ be a prior for the local coordinate
$t$, where $\theta=\theta_0+\sqrt\eps\,t$. In the original parameter
coordinate its standard deviation is $s\sqrt\eps$, while the truncation
radius is $b_\eps=\eps^{1/4}$. Define the truncation interval and prior by
\[
I_\eps^{\mathrm{tr}}=[-\eps^{-1/4},\eps^{-1/4}],
\qquad
\pi_{\eps,s}=\gamma_s(\,\cdot\mid I_\eps^{\mathrm{tr}}),
\qquad
q_{\eps,s}=\gamma_s((I_\eps^{\mathrm{tr}})^c)
=2\Phi(-\eps^{-1/4}/s).
\]
Extend the affine Gaussian mean to all $t\in\R$ for the auxiliary likelihood calculation under $\gamma_s$. Write $\mathbb Q_{\eps,s}$ and $\mathbb P_{\eps,s}$ for the joint laws of the parameter and history under $\gamma_s$ and $\pi_{\eps,s}$, respectively. Algorithmic randomization is included in the history. The Gaussian prior gives an explicit posterior calculation. Truncation places the prior entirely within $K$, and the discarded probability $q_{\eps,s}\to0$ transfers the resulting bound to this admissible parameter range.

Let $\widehat v$ be the feasible recommendation after $n$ completed calibration episodes. Multiplying the conditional episode likelihoods gives the likelihood ratio relative to $\theta_0$:

\[
\exp\left\{
\sqrt{\eps}\,t
\sum_{i=1}^{n}
\bigl[S_{E,v_i}-\theta_0J_E(v_i)\bigr]
-
\frac{\eps t^2}{2}\mathcal I_{E,n}
\right\}.
\]

Each calibration schedule is selected from the preceding observations. These choices and the algorithmic randomization contribute no additional parameter dependent factor to the likelihood.

Under the auxiliary law $\mathbb Q_{\eps,s}$, multiplying by the Gaussian prior adds $-t^2/(2s^2)$ to the log likelihood. Completing the square gives a Gaussian posterior with variance $P_n^{-1}$, where

\[
P_n=s^{-2}+\eps\mathcal I_{E,n}.
\]

Define

\[
F_\eps(P)
=
2\Phi(r_\eps\sqrt P)-1,
\]

the probability assigned by a centered Gaussian of precision $P$ to the interval $[-r_\eps,r_\eps]$.

Conditional on the observed history, the recommendation $\widehat v$ is fixed and its success set $D_\eps(\widehat v)$ has diameter at most $2r_\eps$. Such a set lies in an interval of that length. A Gaussian assigns the greatest probability to an interval of fixed length when the interval is centered at its mean. Consequently,

\[
\begin{aligned}
\mathbb Q_{\eps,s}
\{t\in D_\eps(\widehat v)\}
&\le
\mathbb E_{\mathbb Q_{\eps,s}}
F_\eps(P_n)\\
&\le
F_\eps(s^{-2}+\eps nJ_E^\star).
\end{aligned}
\]

The second inequality uses $\mathcal I_{E,n}\le nJ_E^\star$ and the monotonicity of $F_\eps$.

The success set is contained in $I_\eps^{\mathrm{tr}}$. Since $\mathbb P_{\eps,s}$ is the auxiliary joint law conditioned on this interval,

\[
\begin{aligned}
\mathbb Q_{\eps,s}
\{t\in D_\eps(\widehat v)\}
&=
(1-q_{\eps,s})
\mathbb P_{\eps,s}
\{t\in D_\eps(\widehat v)\}\\
&\ge
(1-q_{\eps,s})(1-\delta).
\end{aligned}
\]

The last inequality follows from the uniform regret guarantee on $K$. Combining the two bounds gives

\[
(1-q_{\eps,s})(1-\delta)
\le
F_\eps(s^{-2}+\eps nJ_E^\star).
\]

For fixed $s$, we have $q_{\eps,s}\to0$ and $r_\eps^2\to2/a(\theta_0)$. Since $F_\eps(P)=2\Phi(r_\eps\sqrt P)-1$, continuity and monotonicity of the Gaussian distribution function give

\[
\liminf_{\eps\downarrow0}
\eps N_E^{\mathrm{fix}}(\eps,\delta;K)
\geq
\frac{a(\theta_0)z_{1-\delta/2}^2/2-s^{-2}}
{J_E^\star}.
\]

Letting $s\to\infty$ and choosing interior points whose curvature approaches $a_K^\star$ yields

\[
\liminf_{\eps\downarrow0}
\eps N_E^{\mathrm{fix}}(\eps,\delta;K)
\geq
\frac{a_K^\star z_{1-\delta/2}^2}{2J_E^\star}.
\]

Together with the upper bound, this proves Theorem~\ref{thm:minimax-orders}.
\popQED

\subsection{Proof of Corollary~\ref{cor:adaptive-stopping}}
\label{proof:adaptive-stopping}
\pushQED{\qed}

The fixed budget construction in Appendix~\ref{proof:minimax-orders} is a
valid stopping procedure with a deterministic stopping time. It therefore
gives the same upper bound for the worst case expected episode count.
For the lower bound, use the local coordinate $\theta=\theta_0+\sqrt{\eps}\,t$, the priors $\gamma_s$ and $\pi_{\eps,s}$, the success sets $D_\eps(v)$, and the function $F_\eps$ from Appendix~\ref{proof:minimax-orders}. Write $\mathbb E_{\eps,s}$ for expectation under the joint law $\mathbb P_{\eps,s}$ associated with the truncated prior.

For the expected stopping lower bound, consider a uniformly correct rule with finite worst case expected stopping
time
\[
M=\sup_{\theta\in K}\mathbb E_\theta\mathcal T<\infty.
\]
For $m\ge1$, set $\mathcal T_m=\mathcal T\wedge m$. Let $\widehat v_m$ equal the terminal recommendation on $\{\mathcal T\le m\}$, and choose any fixed feasible schedule otherwise. Since the prior is supported on parameters in $K$,

\[
\begin{aligned}
\mathbb E_{\eps,s}\mathcal T_m
&\le \mathbb E_{\eps,s}\mathcal T\\
&=
\int_{I_\eps^{\mathrm{tr}}}
\mathbb E_{\theta_0+\sqrt{\eps}\,t}\mathcal T\,
\pi_{\eps,s}(dt)
\le M.
\end{aligned}
\]

The likelihood calculation in Appendix~\ref{proof:minimax-orders} applies to the history observed up to $\mathcal T_m$. On each event $\{\mathcal T_m=k\}$, the conditional episode likelihoods multiply as in the calculation with $n=k$. The stopping decision is determined by the observed history and contributes no additional parameter dependent factor. Under the auxiliary Gaussian prior, the posterior is therefore Gaussian with precision

\[
P_{\mathcal T_m}
=
s^{-2}+\eps\mathcal I_{E,\mathcal T_m}.
\]

Define the local success event

\[
A_m=\{t\in D_\eps(\widehat v_m)\}.
\]

Conditional on the stopped history, the success set has diameter at most $2r_\eps$. The Gaussian interval bound from Appendix~\ref{proof:minimax-orders} gives

\[
\mathbb Q_{\eps,s}(A_m)
\le
\mathbb E_{\mathbb Q_{\eps,s}}
F_\eps(P_{\mathcal T_m}).
\]

The event $A_m$ requires $t\in I_\eps^{\mathrm{tr}}$. Splitting the auxiliary expectation according to whether $t$ belongs to this interval, and using $0\le F_\eps\le1$, gives

\[
\begin{aligned}
(1-q_{\eps,s})
\mathbb P_{\eps,s}(A_m)
&=
\mathbb Q_{\eps,s}(A_m)\\
&\le
\mathbb E_{\mathbb Q_{\eps,s}}
F_\eps(P_{\mathcal T_m})\\
&\le
(1-q_{\eps,s})
\mathbb E_{\eps,s}
F_\eps(P_{\mathcal T_m})
+q_{\eps,s}.
\end{aligned}
\]

Set $e_{\eps,s}=q_{\eps,s}/(1-q_{\eps,s})$. Uniform correctness on $K$ and Markov's inequality imply

\[
\begin{aligned}
1-\delta
&\le
\mathbb P_{\eps,s}(A_m)
+
\mathbb P_{\eps,s}(\mathcal T>m)\\
&\le
\mathbb E_{\eps,s}
F_\eps(P_{\mathcal T_m})
+e_{\eps,s}+\frac{M}{m}.
\end{aligned}
\]

With $\phi$ denoting the standard normal density, direct differentiation gives

\[
F_\eps''(P)
=
-\frac{
r_\eps\phi(r_\eps\sqrt P)
(1+r_\eps^2P)
}{2P^{3/2}}
<0.
\]

Thus $F_\eps$ is concave. Jensen's inequality, the cumulative information bound, and $\mathbb E_{\eps,s}\mathcal T_m\le M$ yield

\[
\begin{aligned}
\mathbb E_{\eps,s}
F_\eps(P_{\mathcal T_m})
&\le
F_\eps\left(
s^{-2}+\eps
\mathbb E_{\eps,s}\mathcal I_{E,\mathcal T_m}
\right)\\
&\le
F_\eps\left(
s^{-2}+\eps J_E^\star
\mathbb E_{\eps,s}\mathcal T_m
\right)\\
&\le
F_\eps(s^{-2}+\eps J_E^\star M).
\end{aligned}
\]

Letting $m\to\infty$ at fixed $\eps,s$ gives

\[
1-\delta
\le
F_\eps(s^{-2}+\eps J_E^\star M)
+e_{\eps,s}.
\]
Thus every uniformly correct rule satisfies, for sufficiently small $\eps$,
\[
\eps M\geq\frac1{J_E^\star}
\left\{\frac{z_{1-(\delta+e_{\eps,s})/2}^2}{r_\eps^2}
-s^{-2}\right\}.
\]
The lower bound is immediate when $M=\infty$. Taking the infimum over
rules, then $\eps\downarrow0$ at fixed $s$, and then $s\to\infty$, gives
the bound at $\theta_0$. Approximating $a_K^\star$ by interior curvatures
proves
\[
\liminf_{\eps\downarrow0}
\eps N_E^{\mathrm{seq}}(\eps,\delta;K)
\geq
\frac{a_K^\star z_{1-\delta/2}^2}{2J_E^\star}.
\]
Combining this lower bound with the deterministic stopping upper bound
proves Corollary~\ref{cor:adaptive-stopping}.
The scalar fixed width principle underlying the stopping comparison is
classical \citep{steinwald1947}. The local success diameter and cumulative
information bound transfer it to bounded rate execution regret.

Throughout this proof $\delta\in(0,1/2)$ is fixed. The high confidence
expansion follows afterward from
$z_{1-\delta/2}^2\sim2\log(1/\delta)$, in the order
\[
m\to\infty,\qquad \eps\downarrow0,\qquad s\to\infty,
\qquad \delta\downarrow0.\qedhere
\]
\popQED

\section{Finite Observations and Covariance Robustness}
\label{app:robustness-proofs}

\subsection{Proof of Proposition~\ref{prop:finite-tape}}
\label{proof:finite-tape}
\pushQED{\qed}

Let

\[
0=t_{H,1}<\cdots<t_{H,H}=T+U
\]

be sampling grids. Retain existing observation times as the grids are refined, and let the largest gap $\Delta_H$ tend to zero. Write $I_{H,j}=(t_{H,j-1},t_{H,j}]$. The price noise at time zero is deterministic, so this coordinate is omitted. Let $K_H$ be the covariance matrix of the remaining noise coordinates, obtained by evaluating $\mathsf K$ at the positive observation times.

The discrete cost functional $L_{v,H}$ approximates the continuous cost functional $L_v$ defined in Section~\ref{sec:physical-feedback}. It weights the value of $f$ at each interval's right endpoint by the quantity executed during that interval:
\[
L_{v,H}f=\frac1Q\sum_{j=2}^H
\left(\int_{I_{H,j}\cap[0,T]}v(s)\,ds\right)f(t_{H,j}).
\]
For $f\in\Hcm$, Cauchy--Schwarz gives
\[
|f(t)-f(s)|\leq\overline\sigma\sqrt{|t-s|}\,\|f\|_{\Hcm}.
\]
Since the interval quantities sum to $Q$, it follows that
\[
\sup_{v\in\Vset}\|L_{v,H}-L_v\|_{\Hcm^*}
\leq\overline\sigma\sqrt{\Delta_H}.
\]
The same notation $L_{v,H}$ denotes the row vector of interval weights.
Write $Y_{v,H}$ and $m_{\theta,v,H}$ for the sampled tape and its mean. The finite observations are

\[
Y_{v,H}=m_{\theta,v,H}+X_H,
\qquad
C_{v,H}=L_{v,H}Y_{v,H}+\tau Z,
\]

where $X_H\sim N(0,K_H)$ and $Z$ is an independent standard normal variable. Given the sampled tape, the cost adds only the independent residual $\tau Z$, whose distribution does not depend on $\theta$. Thus the joint information equals the sampled tape information for every $\tau\ge0$.

Replacing sampled prices by their successive increments preserves information, since the prices can be recovered by summing the increments. The noise increments are independent Gaussian variables. On each observation interval $I_{H,j}$, let $(\dot r_v)_H$ and $(\sigma^2)_H$ denote the interval averages of the mean sensitivity derivative and the noise variance density. For $t\in I_{H,j}$, these are

\[
\begin{aligned}
(\dot r_v)_H(t)
&=
\frac{r_v(t_{H,j})-r_v(t_{H,j-1})}{|I_{H,j}|},\\
(\sigma^2)_H(t)
&=
\frac1{|I_{H,j}|}
\int_{I_{H,j}}\sigma(s)^2\,ds.
\end{aligned}
\]

Adding the information from the independent price increments gives

\[
\begin{aligned}
J_{CY,H}(v)
&=
\sum_{j=2}^{H}
\frac{
\{r_v(t_{H,j})-r_v(t_{H,j-1})\}^{2}
}{
\int_{I_{H,j}}\sigma(t)^2\,dt
}\\
&=
\int_0^{T+U}
\frac{[(\dot r_v)_H(t)]^2}{(\sigma^2)_H(t)}\,dt.
\end{aligned}
\]

The convolution formula in Appendix~\ref{proof:strict-information} gives

\[
\dot r_v(t)=\frac1Q\int_0^{t\wedge T}H_h'(t-s)v(s)\,ds.
\]

The rate bound implies

\[
|\dot r_v(t)|\le B,
\qquad
|\dot r_v(t)-\dot r_v(s)|\le L|t-s|,
\]

with constants independent of $v$. One may take

\[
B=\|H_h'\|_\infty,
\qquad
L=\|H_h''\|_\infty+\frac RT|H_h'(0)|,
\]

where the norms are over $[0,T+U]$.

The interval averages satisfy $|(\dot r_v)_H-\dot r_v|\leq L\Delta_H$ and $(\sigma^2)_H\geq\underline\sigma^2$. Weighted Cauchy--Schwarz and these bounds give

\[
\begin{aligned}
0
&\leq J_{CY}(v)-J_{CY,H}(v)\\
&\leq
\frac{2BL(T+U)}{\underline\sigma^2}\Delta_H
+
\frac{B^2}{\underline\sigma^4}
\|\sigma^2-(\sigma^2)_H\|_{L^1}.
\end{aligned}
\]

Interval averaging does not increase the $L^1$ norm. Approximating $\sigma^2$ in $L^1$ by a continuous function shows that

\[
\|\sigma^2-(\sigma^2)_H\|_{L^1}\longrightarrow0.
\]

Both terms in the information bound therefore vanish uniformly over admissible schedules.

The limiting integral is the squared Cameron--Martin norm of the recovery response, which equals the continuous tape information in Proposition~\ref{prop:physical-information}.

\[
\int_0^{T+U}\frac{\dot r_v(t)^2}{\sigma(t)^2}\,dt
=
\|r_v\|_{\Hcm}^2
=
J_{CY}(v).
\]

The proved convergence of $L_{v,H}$ gives uniform convergence of the cost
mean sensitivity and variance. The limiting variance is uniformly positive,
so the scalar cost information converges uniformly as well. Taking suprema
over the control class yields
\[
J_{E,H}^\star\longrightarrow J_E^\star.
\]
The continuum gap in Theorem~\ref{thm:strict-information} is positive, so its
strict sign is preserved from a finite grid onward.

For the measurement noise extension, suppose the grids are quasiuniform with mesh $\Delta_H$ and the independent coordinate noise has variance $\eta_H^2$. The observed tape and the cost record are generated by
\[
Y_{v,H}^{\mathrm{obs}}
=
m_{\theta,v,H}+X_H+\eta_H\xi_H,
\qquad
C_{v,H}
=
L_{v,H}(m_{\theta,v,H}+X_H)+\tau Z,
\]
where $\xi_H$ has independent standard Gaussian coordinates and is independent
of $(X_H,Z)$. Thus the tape covariance is $K_H+\eta_H^2I$, the tape and
cost cross covariance is $K_HL_{v,H}^\top$, and the cost variance is
$L_{v,H}K_HL_{v,H}^\top+\tau^2$. We establish the same limit by first
approximating a fixed finite set of positive observation times. Assume that
averaging windows have widths $b_H$ satisfying
\[
b_H\to0,
\qquad
\frac{b_H}{\Delta_H}\to\infty,
\qquad
\frac{\eta_H^2\Delta_H}{b_H}\to0.
\]
The first condition shrinks each averaging window around its target time. The second ensures that the number of observations within each window grows without bound. The third makes the variance of the averaged measurement noise tend to zero.

Fix $0<s_1<\cdots<s_m\leq T+U$, and average the observed grid coordinates
in a window of width $b_H$ around each $s_i$. Use a one sided window at
$T+U$. For all sufficiently large $H$ the windows are disjoint, and
quasiuniformity gives at least a constant times $b_H/\Delta_H$ coordinates
in each window. The measurement noise variance of each average is therefore
$O(\eta_H^2\Delta_H/b_H)$.

Using $X(t)=\int_0^t\sigma(u)\,dW(u)$, Itô isometry and the volatility bound give
\[
\mathbb E|X(t)-X(s_i)|^2
=
\int_{t\wedge s_i}^{t\vee s_i}\sigma(u)^2\,du
\leq
\overline\sigma^2|t-s_i|.
\]
Within an averaging window of width $b_H$, Jensen's inequality therefore bounds the mean squared error of the averaged process relative to $X(s_i)$ by $\overline\sigma^2b_H$. Its mean square norm is consequently $O(b_H^{1/2})$.

Consequently, the covariance matrix of the local averages converges to

\[
K^{(m)}=(\mathsf K(s_i,s_j))_{i,j=1}^{m}.
\]

Since $|\dot r_v|\le B$, averaging within a window of width $b_H$ changes each mean sensitivity by at most $Bb_H$, uniformly over admissible schedules. The averaged sensitivities therefore converge uniformly to $(r_v(s_i))_{i=1}^{m}$.

The matrix $K^{(m)}$ is positive definite. In this fixed dimension its
inverse depends continuously on its entries. If $\overline J_{m,H}(v)$
is the information in the local averages and $J_m(v)$ is that in the
noiseless observations at $s_1,\ldots,s_m$, then
\[
\sup_{v\in\Vset}|\overline J_{m,H}(v)-J_m(v)|\longrightarrow0
\quad\text{as }H\to\infty.
\]
The local averages are functions of the finite observed tape. Conversely,
the finite tape and its cost can be generated from the continuous tape by
evaluation, the functional $L_{v,H}$, and independent parameter free noise.
The information processing inequality therefore gives
\[
\overline J_{m,H}(v)\leq J_{CY,H}(v)\leq J_{CY}(v).
\]
Choose finite sets of positive observation times that retain earlier points and include $T+U$. Their largest gap, after adjoining zero, tends to zero. The increment calculation above gives

\[
\sup_v\{J_{CY}(v)-J_m(v)\}\longrightarrow0
\qquad(m\to\infty).
\]

Consequently,

\[
\limsup_{H\to\infty}\sup_{v\in\Vset}
\{J_{CY}(v)-J_{CY,H}(v)\}
\leq\sup_{v\in\Vset}\{J_{CY}(v)-J_m(v)\},
\]
and letting $m\to\infty$ proves uniform joint information convergence.
The cost marginal is unchanged by measurement noise and has the uniform
limit already proved. Time zero adds only parameter free measurement noise,
so it may be discarded. The comparison also applies at $\tau=0$ without
inverting a singular joint covariance. Taking suprema again proves the
optimized limits and the eventual strict information ordering.
\popQED

\subsection{Proof of Proposition~\ref{prop:covariance-radius}}
\label{proof:covariance-radius}
\pushQED{\qed}

Fix a calibration schedule $v$ and observation model $E$. For a linear statistic $\ell$ of the observations, let $b_{E,v}(\ell)$ denote its mean sensitivity. Write $\Gamma_E^0(v)[\ell]$ and $\Gamma_E^\Sigma(v)[\ell]$ for its variances under the original and alternative Gaussian noise specifications. The mean sensitivity is unchanged by the covariance perturbation.

Baseline Cameron--Martin regularity gives

\[
b_{E,v}(\ell)^2
\leq J_E^0(v)\Gamma_E^0(v)[\ell].
\]

For $\rho_\Sigma<1$, the covariance bounds preserve zero variance statistics and mean square convergence of linear statistics. The mean sensitivity therefore extends to the same limits under both specifications.

For either known, parameter independent Gaussian covariance, the score is a mean square limit of linear statistics of the centered data. Its covariance with $\ell$ equals $b_{E,v}(\ell)$, and its variance equals the Fisher information. Cauchy--Schwarz and approximation of the score by linear statistics give

\[
J_E(v)
=
\sup_{\ell:\,\Gamma_E(v)[\ell]>0}
\frac{b_{E,v}(\ell)^2}{\Gamma_E(v)[\ell]}.
\]

Applying the covariance bounds to each denominator yields

\[
\frac{J_E^0(v)}{1+\rho_\Sigma}
\leq J_E^\Sigma(v)
\leq
\frac{J_E^0(v)}{1-\rho_\Sigma}.
\]

Taking suprema over admissible schedules preserves both inequalities. Consequently,

\[
\frac{J_{CY}^{\star,\Sigma}}{J_C^{\star,\Sigma}}
\geq
R_0\frac{1-\rho_\Sigma}{1+\rho_\Sigma}
>1
\]

whenever

\[
\rho_\Sigma<\frac{R_0-1}{R_0+1}.
\]

Under the regularity conditions of Theorem~\ref{thm:minimax-orders}, the mean model and decision loss remain unchanged. Repeating calibration schedules whose information approaches $J_E^{\star,\Sigma}$ gives the upper complexity constant. The information bound for each episode gives the matching lower constant. Their common value is

\[
\frac{a_K^\star z_{1-\delta/2}^2}
{2J_E^{\star,\Sigma}}.
\]

The strict information inequality therefore gives a strictly smaller minimax calibration episode constant for completed tape feedback.

For the Gaussian tape model in Section~\ref{sec:physical-feedback}, let $\sigma_0$ and $\tau_0$ denote the original noise scales. Sufficient conditions for the covariance comparison are

\[
\begin{aligned}
(1-\rho_\Sigma)\sigma_0(s)^2
&\leq \sigma(s)^2
\leq (1+\rho_\Sigma)\sigma_0(s)^2,
&&0\leq s\leq T+U,\\
(1-\rho_\Sigma)\tau_0^2
&\leq \tau^2
\leq (1+\rho_\Sigma)\tau_0^2.
\end{aligned}
\]

To verify this, let $F_v(s)=\int_s^T v(t)\,dt$ be the remaining execution quantity for $s\leq T$, and set $F_v(s)=0$ after $T$. A finite linear combination of the centered cost and tape observations has the form

\[
\ell
=
c(L_vX+\tau Z)
+
\sum_{j=1}^{m}a_jX(t_j),
\qquad
0\leq t_j\leq T+U,
\]

with real coefficients $c,a_1,\ldots,a_m$. Using the integral representation of $L_vX$ from Appendix~\ref{proof:physical-information}, It\^o isometry and independence of $Z$ give

\[
\operatorname{Var}(\ell)
=
\int_0^{T+U}
\sigma(s)^2
\left[
\frac{cF_v(s)}{Q}
+
\sum_{j=1}^{m}a_j\mathbf1_{\{s\leq t_j\}}
\right]^2 ds
+
c^2\tau^2.
\]

The original variance has the same expression with $\sigma_0$ and $\tau_0$. The relative bounds on the noise scales therefore give the required variance comparison for every such linear combination, uniformly over admissible schedules. The comparison passes to mean square limits. Taking $m=0$ also covers cost feedback. When $\tau_0=0$, the assumed bounds give $\tau=0$, so the same calculation includes the case in which cost is determined by the tape.
\popQED

\end{document}